\documentclass[prl,aps,reprint,secnumarabic,floatfix,amssymb,superscriptaddress,longbibliography]{revtex4-2}

\usepackage{amsmath,amsthm,amssymb}
\usepackage{bm}
\usepackage{graphicx}
\usepackage{mathtools}
\usepackage[dvipsnames]{xcolor}
\usepackage{booktabs}
\usepackage[pdfencoding=auto,naturalnames]{hyperref}
\usepackage{microtype}

\hypersetup{
  colorlinks=true,
  citecolor=Blue,
  urlcolor=Blue,
  linkcolor=Blue,
  breaklinks=true
}

\newtheorem{theorem}{Theorem}

\newtheorem{stheorem}{Theorem}

\newtheorem{slemma}{Lemma}

\theoremstyle{remark}

\theoremstyle{plain}

\newcommand{\Tr}{\operatorname{Tr}}

\newcommand{\diag}{\operatorname{diag}}

\newcommand{\rank}{\operatorname{rank}}
\newcommand{\cond}{\operatorname{cond}}
\newcommand{\dist}{\operatorname{dist}}
\newcommand{\supp}{\operatorname{supp}}

\newcommand{\E}{\mathbb{E}}
\newcommand{\one}{\mathbf{1}}

\newcommand{\ii}{\mathrm{i}}
\newcommand{\ket}[1]{\lvert #1\rangle}
\newcommand{\bra}[1]{\langle #1\rvert}
\newcommand{\braket}[2]{\langle #1\vert #2\rangle}
\newcommand{\ketbra}[2]{\lvert #1\rangle\!\langle #2\rvert}
\newcommand{\proj}[1]{\lvert #1\rangle\!\langle #1\rvert}
\newcommand{\kket}[1]{\lvert #1\rangle\!\rangle}
\newcommand{\bbra}[1]{\langle\!\langle #1\rvert}
\newcommand{\avg}[1]{\langle #1\rangle}
\newcommand{\norm}[1]{\lVert #1\rVert}
\newcommand{\abs}[1]{\lvert #1\rvert}
\newcommand{\op}{\mathrm{op}}

\newcommand{\lmax}{\lambda_{\max}}
\newcommand{\vect}[1]{\bm{#1}}
\newcommand{\Pone}{P^{(1)}}
\newcommand{\Ptwo}{P^{(2)}}

\newcommand{\symdiff}{\triangle}
\newcommand{\up}{\uparrow}
\newcommand{\dn}{\downarrow}

\newcommand{\ssll}{\hspace{-1em}---}

\begin{document}

\title{Absence of Fermionic Strong-to-Weak Symmetry Breaking under Finite Dephasing}
\author{Zhou-Quan Wan}
\email{zwan@flatironinstitute.org}
\affiliation{Center for Computational Quantum Physics, Flatiron Institute, New York, New York 10010, USA}

\author{Shao-Kai Jian}
\email{skjian@tsinghua.edu.cn}
\affiliation{Department of Physics, Tsinghua University, Beijing 100084, China}

\date{\today}

\begin{abstract}
We investigate strong-to-weak spontaneous symmetry breaking (SWSSB) for fermionic states in arbitrary dimensions subject to onsite density dephasing of any fixed finite strength. 
We establish a no-go theorem for $U(1)$ SWSSB in the single-fermion channel at fixed particle number and for $\mathbb Z_2$ fermion-parity SWSSB even in the presence of particle-number fluctuations.
By interpreting the fidelity correlator in terms of environmental decoding of fermionic signs, we derive a bound on the spatially integrated R\'enyi-1 correlators, which precludes long-range order. 
We further rule out macroscopic R\'enyi-2 order for any onsite fermion-odd operator and show that pure fermionic Gaussian states retain their undephased spatial decay exponents under finite dephasing. 
Our findings establish fundamental constraints on the emergence of order in fermionic open quantum systems.
\end{abstract}

\maketitle

\paragraph{Introduction.}\label{sec:intro}\ssll
In an open system, a symmetry can be strong, holding along every trajectory, or only weak, holding on average~\cite{buca2012,albert2014,degroot2022,lieu2020,ma2023}. 
Strong-to-weak spontaneous symmetry breaking (SWSSB) corresponds to long-range order of charged operators between the ket and bra sectors of the density matrix, despite the absence of such order in conventional two-point correlation functions~\cite{gu2025,wang2026review,ogunnaike2023,ma2025,bao2026,fan2024,lee2023,sala2024,sun2025,lessa2025}. 
SWSSB characterizes mixed-state phases~\cite{lessa2025,coser2019,sang2024,rakovszky2024,moharramipour2024,sang2025markov,zhang2025weak,divi2026,liu2026local,zhang2026local,sang2026prx} and underlies diffusive hydrodynamics~\cite{ogunnaike2023,crossley2017,huang2025hydro,delacretaz2026,cheng2026effective,asafov2026diffusive}, quantum-memory thresholds, mixed topological order~\cite{ma2025,bao2026,fan2024,wang2023intrinsic,sohal2024,ellison2025,zhang2024oneform,kuno2024}, and decoherence-induced transitions~\cite{lee2023,leeYouXu2025,garratt2023,zou2023,ziereis2025,wei2026swssbexp,li2026relaxation}. 
Its intrinsic diagnostics, the fidelity and R\'enyi-1 correlators~\cite{lessa2025,uhlmann1976,jozsa1994,liu2025wightman,weinstein2025}, involve the square root of the density matrix, making them hard to evaluate analytically, numerically, and experimentally~\cite{feng2025prl}. 
Therefore, controlled R\'enyi-1 results rely largely on replica analytic continuation~\cite{liu2025wightman,chen2025syk} or exact statistical-mechanics mappings in solvable models~\cite{lessa2025,weinstein2025}, whereas many studies instead probe the R\'enyi-2 correlator~\cite{fan2024,lee2023,sala2024,sun2025}, whose ordering threshold can differ~\cite{lessa2025,weinstein2025,yang2026hierarchy}.

Projective imaging in quantum-gas microscopes~\cite{cheuk2015,haller2015,parsons2015} realizes full density dephasing for lattice fermions, where $U(1)$ SWSSB was predicted and observed~\cite{su2025,wang2026experiment,sarma2026}. 
More generally, finite dephasing can be induced by off-resonant light scattering~\cite{pichler2010,gerbier2010,sarkar2014,luschen2017,bouganne2020}. 
Whether SWSSB survives such finite dephasing in the thermodynamic limit remains open~\cite{sarma2025chern,wang2026fqh,sarmaXu2026inequality} and the evidence seems conflicting. 
Finite-strength dephasing can induce SWSSB in spin and bosonic systems, as well as in fermionic systems with dissipative hopping~\cite{fan2024,lee2023,sala2024,lessa2025,chen2024separability,chen2025syk,kim2024syk,guo2025prxq,hauser2026,haga2026,tang2026,wan2026}. 
For density dephasing of fermion states, replica field theory also predicts a finite-strength transition~\cite{sarma2026,sarmaXuWang2026}. 
Yet for the R\'enyi-2 correlator, the Choi state of a density-dephased Fermi sea, which is a soft Jastrow state, shows no long-range pair order~\cite{yokoyama1987,metzner1988,gebhard1988,yokoyama2002}. 
Nevertheless, the R\'enyi-1 and fidelity diagnostics still lack controlled results.

\begin{figure}[t]
\centering
\includegraphics[width=\columnwidth]{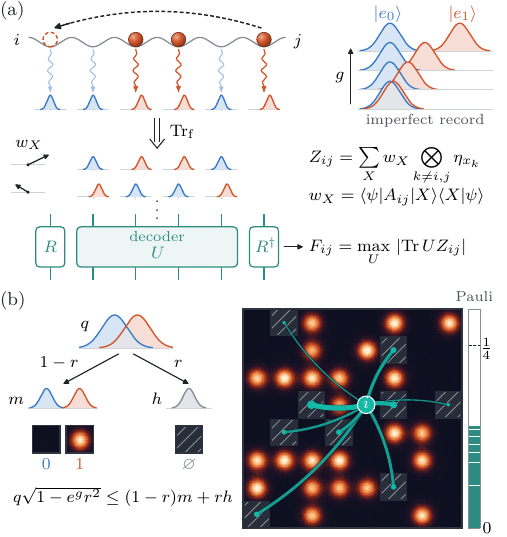}
\caption{Physical mechanism of Theorem~\ref{thm:r1_main}. 
(a) Dephasing is purified by local bath records, whose overlap $\braket{e_0}{e_1}=e^{-g/2}$ shrinks as $g$ grows (right). 
Tracing out the fermions after the hop $j\rightarrow i$ leaves the bath operator $Z_{ij}$, a sum of record strings weighted by $w_X$; these weights carry the fermionic sign of the hop. 
In $U_{\rm dec}=R\otimes U\otimes R^\dagger$, fixed rotations $R,R^\dagger$ realign the endpoints while the decoder $U$ reads the remaining bath records to align the signs. 
At finite $g$ the records overlap, so the alignment is only partial, and $F_{ij}=\max_U|\Tr UZ_{ij}|$. 
(b) An imperfect record ($q$) is traded for one revealed ($m$) with probability $1-r$ or erased ($h$) with probability $r$. 
Revealed records condition $\ket{\psi}$ on a pure state $\ket{\psi_z}$, while the decoder is blind on the erased sites (hatched), to which Pauli exclusion caps the total hopping weight from $i$ at $1/4$ (teal).}
\label{fig:mechanism}
\end{figure}

Here we close this gap: under density dephasing of any finite strength, Pauli exclusion forbids macroscopic fermion-odd order in the R\'enyi-1 and fidelity correlators, for every pure state and in every dimension. 
This rules out $U(1)$ SWSSB at fixed particle number and $\mathbb{Z}_2$ parity SWSSB at definite parity. 
Our replica-free argument purifies the dephasing with a bath of occupation records (Fig.~\ref{fig:mechanism}), so the fidelity correlator measures how well a decoder reading them can compensate for the fermionic signs associated with hopping~\cite{uhlmann1976}. 
With perfect records, the decoder can eliminate all fermionic signs, effectively allowing the fermions to condense as hard-core bosons.
However, at finite dephasing, the decoder cannot perfectly distinguish different occupation configurations. 
We quantify this limitation by comparing imperfect occupation records with perfect records that are randomly erased, which allows us to use Pauli exclusion to constrain the correlations involving the erased sites. 
We find that overcoming this constraint to establish macroscopic order requires a dephasing strength that scales at least logarithmically with the system volume. 

We also bound the R\'enyi-2 correlator, which is widely studied in experiments and replica field theories. 
For every pure state, a size-independent spectral bound of the R\'enyi-2 correlation matrix excludes macroscopic order and isotropic decay slower than $r^{-d}$ in $d$ dimensions.
Moreover, we show that for Gaussian states, finite dephasing leaves the spatial decay exponents of the R\'enyi-2 correlators unchanged (Table~\ref{tab:summary}).
Macroscopic fermion-odd SWSSB thus requires complete density dephasing. At finite dephasing, SWSSB may instead arise from sufficiently high initial entropy~\cite{lessa2025,zhang2026local}, or dissipative processes that move fermions~\cite{chen2024separability,chen2025syk,kim2024syk,shu2026dynamical}.

\paragraph{Setup, R\'enyi-1, and fidelity correlators.}\label{sec:model}\ssll
Consider a normalized pure state $\ket{\psi}$ on a fermionic system of size $V$ with modes $c_i$ for $i \in \Lambda = \{1,\dots,V\}$.
In the Fock state basis $\ket{X} = (\prod_{i\in X}^{\uparrow} c_i^\dagger)\ket{0}$, where $\prod^{\uparrow}$ denotes the product ordered by increasing $i$, we expand $\ket{\psi} = \sum_{X\subseteq\Lambda}\psi(X)\ket{X}$.
We evolve $\rho_0 = \proj{\psi}$ under independent onsite density dephasing of strength $g \ge 0$, $\partial_g\rho_g = -\frac{1}{2}\sum_{i\in\Lambda} [n_i, [n_i, \rho_g]]$~\cite{luschen2017,pichler2010}, obtaining
\begin{equation}\label{eq:channel}
    \rho_g(X,Y) = \psi(X)\psi^*(Y)\, e^{-\frac{g}{2}\abs{X\symdiff Y}},
\end{equation}
where $X\symdiff Y$ is the symmetric difference of occupied sets.
A unitary $\mathcal{U}$ is a strong symmetry of $\rho_g$ if $\mathcal{U}\rho_g = e^{\ii\phi}\rho_g$ and a weak symmetry if only $\mathcal{U}\rho_g \mathcal{U}^\dagger = \rho_g$. 
Any symmetry of the initial state $\ket{\psi}$ that commutes with all $n_i$, such as particle number or fermion parity, remains an exact strong symmetry of $\rho_g$. 
Its SWSSB can only be detected in nonlinear correlations of local charged operators.

For local charged operators $\{O_i\}$ with $\norm{O_i}_{\op} = 1$, such as $c_i$ for $U(1)$ or $\gamma_i=c_i+c_i^\dagger$ for $\mathbb{Z}_2$ parity, we set $A_{ij} = O_i^\dagger O_j$ and define the R\'enyi-1 and fidelity correlators~\cite{uhlmann1976,jozsa1994,lessa2025,liu2025wightman,weinstein2025} for any state $\rho$ as
\begin{equation}\label{eq:P1_F_def}
    \Pone_{ij} = \Tr\bigl(\sqrt{\rho}\, A_{ij}\sqrt{\rho}\, A_{ij}^\dagger\bigr), \qquad F_{ij} = \norm{\sqrt{\rho}\, A_{ij}\sqrt{\rho}}_1,
\end{equation}
where $\norm{\cdot}_1$ denotes the trace norm. 
$\Pone_{ij}$ is a two-point correlator in the canonical purification $\kket{\sqrt{\rho}}$, and $F_{ij}$ is the Uhlmann root fidelity between $\rho$ and $A_{ij}\rho A_{ij}^\dagger$.
Both $\Pone$ and $F$ are real symmetric with nonnegative entries. 
They obey~\cite{liu2025wightman,weinstein2025}
\begin{equation}\label{eq:sandwich}
    F_{ij}^2 \le \Pone_{ij} \le F_{ij} \le 1,
\end{equation}
so they diagnose SWSSB equivalently. 
Proofs of this and all other results are given in the Supplemental Material (SM)~\cite{SM}.
Following Yang's off-diagonal long-range order (ODLRO) criterion~\cite{penrose1956,yang1962,yang1989}, macroscopic SWSSB is characterized by the largest eigenvalue $\lmax(\Pone) = \Theta(V)$ as $V \to \infty$, or equivalently, $\lmax(F) = \Theta(V)$.

\paragraph{Pure-state and full-dephasing limits.}\label{sec:limits}\ssll
At $g=0$, $\rho_0$ is pure, so we have $\sqrt{\rho_0} = \rho_0$ and $\Pone_{ij}(\rho_0) = \abs{\bra{\psi}O_i^\dagger O_j\ket{\psi}}^2$. 
Macroscopic order in $\Pone(\rho_0)$ is therefore simply ordinary condensation of $O_i$ in $\ket{\psi}$.
Because the onsite fermion-odd operators, i.e., those anticommuting with $(-1)^{\hat N}$, satisfy $\{O_i,O_j^\dagger\}=0$ on different sites, Pauli exclusion forbids their condensation and keeps $\lmax(\Pone(\rho_0))=\mathcal O(1)$.
By contrast, bosonic operators like Cooper pairs can condense already at $g = 0$.

In the full-dephasing limit as $g\!\to\!\infty$, $\rho_g$ becomes diagonal in the Fock basis and $\sqrt{\rho_\infty} = \sum_X \abs{\psi(X)}\proj{X}$. 
This erases all wave-function phases including fermionic signs: for $O_i=c_i$, $\Pone_{ij}(\rho_\infty)$ and $F_{ij}(\rho_\infty)$ both equal the one-body correlator $\bra{\phi}b_i^\dagger b_j\ket{\phi}$ of the hard-core-boson state $\ket{\phi} = \sum_X \abs{\psi(X)}\ket{X}_b$, where bosons are allowed to condense.
Take, for instance, the equal-superposition state $\ket{\psi_{\mathrm{eq}}}\propto\sum_{\abs{X}=N}\ket{X}$ at filling $\nu=N/V\in(0,1)$. 
Full dephasing produces the maximally mixed $N$-particle state~\cite{lessa2025}, where $\Pone_{ij}=\frac{N(V-N)}{V(V-1)}\to\nu(1-\nu)$ for any $i\neq j$, so $\rho_\infty$ exhibits $U(1)$ SWSSB.
This contrast raises a natural question: can a \emph{finite} dephasing strength already drive a transition into macroscopic SWSSB in the thermodynamic limit?

\paragraph{No-go theorem.}\label{sec:nogo}\ssll
We answer this question in the negative: at any fixed finite $g$, dephasing cannot induce macroscopic SWSSB for any onsite fermion-odd operator.

\begin{theorem}\label{thm:r1_main}
For any normalized pure state $\ket{\psi}$ on $V$ modes under onsite density dephasing of strength $0 \le g < \infty$, let $\Pone$ and $F$ be the correlators in Eq.~\eqref{eq:P1_F_def} evaluated on $\rho_g$ for any onsite fermion-odd operators $\{O_i\}_{i\in\Lambda}$ with $\norm{O_i}_{\op} \le 1$. 
Then for every $i \in \Lambda$
\begin{equation}\label{eq:thm_r1}
    \sum_{j\ne i}(\Pone_{ij})^4 \le \sum_{j\ne i}(F_{ij})^4 \le C_g,
\end{equation}
where $C_g=e^{g}/2$ for $O_i=c_i$ and $C_g=128\,e^{g}$ in general, independent of $V$ and $\ket{\psi}$. Consequently,
\begin{equation}\label{eq:lambda_r1}
    \lmax(\Pone) \le \lmax(F) \le 1 + C_g^{1/4}(V - 1)^{3/4}.
\end{equation}
\end{theorem}
Clearly, $\lmax(\Pone)/V$ and $\lmax(F)/V$ vanish at least as $\mathcal O(V^{-1/4})$ for every pure state at fixed dephasing strength, thereby ruling out macroscopic $U(1)$ SWSSB in the single-fermion channel and $\mathbb{Z}_2$ fermion-parity SWSSB at definite parity.
Since Eq.~\eqref{eq:lambda_r1} follows from Eq.~\eqref{eq:thm_r1} directly via H\"older's inequality on the row sums and $F_{ii}\le 1$, it remains to prove Eq.~\eqref{eq:thm_r1}, which we do below by mapping the fidelity correlator to a decoding problem.

\textbf{Purification by nonorthogonal records}---To avoid computing $\sqrt{\rho_g}$ directly, we purify the dephasing channel with one bath qubit per fermionic mode, as shown in Fig.~\ref{fig:mechanism}(a), which records the occupation $x_k\in\{0,1\}$ of mode $k$ in a normalized state $\ket{e_{x_k}}$. 
These two states are not orthogonal at finite $g$, with $\braket{e_0}{e_1}=e^{-g/2}$.
The record state $\ket{e_X}=\bigotimes_{k\in\Lambda}\ket{e_{x_k}}$ of a Fock state $\ket{X}$ then obeys $\braket{e_Y}{e_X}=e^{-\frac{g}{2}\abs{X\symdiff Y}}$. 
Comparing with Eq.~\eqref{eq:channel}, the fermion--bath state
\begin{equation}\label{eq:purification}
    \ket{\Psi} = \sum_{X\subseteq\Lambda}\psi(X)\ket{X}\otimes\ket{e_X}
\end{equation}
purifies $\rho_g = \Tr_{\mathrm{env}}\proj{\Psi}$.
In this purification, Uhlmann's theorem~\cite{uhlmann1976} gives $F_{ij}$ an interpretation as the maximum overlap achievable by a unitary decoder $U_{\mathrm{dec}}$ acting on the bath alone,
\begin{equation}\label{eq:F_decoder}
    F_{ij}=\max_{U_{\mathrm{dec}}}\abs{\bra{\Psi}(A_{ij}\otimes U_{\mathrm{dec}})\ket{\Psi}}.
\end{equation}
Since the decoder acts only on the bath, we can trace out the fermions and express the decoding problem entirely in terms of the bath operator  $\Tr_{\mathrm{f}}[(A_{ij}\otimes I_{\mathrm{env}})\proj{\Psi}]$. 
The maximization among the decoding unitary further reduces $F_{ij}$ to its trace norm~\cite{SM}, i.e., $F_{ij} = \norm{\Tr_{\mathrm{f}}[(A_{ij}\otimes I_{\mathrm{env}})\proj{\Psi}]}_1$.

In the following, we consider $A_{ij}=c_i^\dagger c_j$.
For $i\ne j$, $A_{ij}$ moves a fermion from site $j$ to site $i$, and leaves the occupations of all other sites unchanged.
This bath operator therefore factorizes into the product of endpoint flips $\ketbra{e_0}{e_1}_i\otimes\ketbra{e_1}{e_0}_j$ and the following operator acting on the remaining qubits:
\begin{equation}\label{eq:record_Z}
    Z_{ij} = \sum_{X\subseteq\Lambda} \bra{\psi}A_{ij}\ket{X}\braket{X}{\psi}\!\bigotimes_{k\ne i,j}\!\eta_{x_k},
\end{equation}
with $\eta_{x_k} = \proj{e_{x_k}}_k$. Each endpoint flip has unit trace norm, attained by a fixed rotation $R$ taking $\ket{e_0}$ to $\ket{e_1}$.  
As shown in Fig.~\ref{fig:mechanism}(a), the decoder thus factors into $U_{\mathrm{dec}} = R\otimes U\otimes R^\dagger$, giving $F_{ij} = \norm{Z_{ij}}_1 = \max_U\abs{\Tr(U Z_{ij})}$.
Here the weights $\bra{\psi}A_{ij}\ket{X}\braket{X}{\psi}$ carry both the wave-function phases and the fermionic signs of the hop, and $U$ reads the record states $\eta_{x_k}$ to compensate them.
At $g=0$, the records are identical, so the decoder cannot distinguish different configurations and we recover $F_{ij}=\abs{\bra{\psi}A_{ij}\ket{\psi}}$.
At $g=\infty$, the records are orthogonal, allowing the decoder to cancel every sign and phase independently and yielding $F_{ij}=\sum_X\abs{\bra{\psi}A_{ij}\ket{X}\braket{X}{\psi}}$. 
At finite $g$, the nonorthogonality of the records limits how well $U$ can undo these phases.

\textbf{Trading imperfect records for erasures}---To quantify this limitation, we examine one site $k\ne i,j$ at a time. 
Depending on whether site $k$ is empty or occupied, its bath qubit carries the record $\eta_0$ or $\eta_1$. 
We can therefore decompose Eq.~\eqref{eq:record_Z} as $Z_{ij} = \eta_0\otimes H_0+\eta_1\otimes H_1$, where $H_0$ and $H_1$ act on the remaining bath qubits.
If the record is perfect, the two parts can be decoded independently, giving $m=\norm{H_0}_1+\norm{H_1}_1$.
If the two occupations leave the same record, the two parts add coherently, giving
$h=\norm{H_0+H_1}_1$.
With the actual imperfect record, the optimal decoding value $q=\norm{Z_{ij}}_1$ lies between these two limits, $h\le q\le m$.

A simple way to interpolate between the two limits is to keep the perfect record with probability $1-r$ and erase it with probability $r$. 
This is equivalent to replacing $\eta_x$ by a classical record $\xi_x=(1-r)\proj{x}+r\proj{\varnothing}$, where $\ket{0}$, $\ket{1}$ and $\ket{\varnothing}$ are mutually orthogonal.
The optimal decoding value is then simply $(1-r)m+rh$.

The advantage of considering the erasure channel is that it allows us to exploit Pauli exclusion on the unmeasured sites.
We therefore seek an upper bound on $q$ in terms of the decoding value of the randomly erased classical record.
To this end, we prove in the SM~\cite{SM} the inequality
$q^2+e^{-g}(m-h)^2\leq m^2$.
For any $0\le r<e^{-g/2}$, applying Cauchy--Schwarz to $(q,e^{-g/2}(m-h))$ and $(\sqrt{1-e^g r^2},e^{g/2}r)$ gives
\begin{equation}\label{eq:bit_lemma}
    q\sqrt{1-e^g r^2}\le (1-r)m+rh = \norm{\xi_0 \otimes H_0 + \xi_1 \otimes H_1}_1.
\end{equation}
Thus, we can afford to erase the record with probability $r$ while paying only a quadratic cost $\mathcal O(e^g r^2)$ relative to the original bath.

\textbf{Decoding reduces to Pauli exclusion}---As illustrated in Fig.~\ref{fig:mechanism}(b), we now apply Eq.~\eqref{eq:bit_lemma} to all sites $k\ne i,j$, replacing each $\eta_{x_k}$ by a classical record $\xi_{x_k}$ with erasure probability $r_k<e^{-g/2}$,
\begin{eqnarray}
    F_{ij} \prod_{k\ne i,j} \sqrt{1-e^g r_k^2} &\le& \norm{ \sum_{X} \bra{\psi}A_{ij}\ket{X}\braket{X}{\psi}\!\bigotimes_{k\ne i,j}\!\xi_{x_k}}_1 \nonumber \\
    &=& \sum_{\Omega,z} P(\Omega)|\bra{\psi}\Pi_z A_{ij}\Pi_z\ket{\psi} |
\end{eqnarray}
where $\Omega$ denotes the measured sites and $z$ their occupations, and $P(\Omega)$ is the probability of $\Omega$ not being erased and $\Pi_z$ projects onto outcome $z$.
With probability $p_z=\norm{\Pi_z\ket{\psi}}^2$, the normalized state conditioned on the outcome $z$ is $\ket{\psi_z}=\Pi_z\ket{\psi}/\sqrt{p_z}$, so the inequality simplifies to 
$F_{ij}\prod_{k\ne i,j}\sqrt{1-e^g r_k^2}
\le \sum_{\Omega,z}P(\Omega)p_z\abs{G^z_{ij}}$.

Now, to treat all sites other than $i$ equivalently, we draw a common erased set $E$ by also including site $j$ with probability $r_j$. 
Previously, we always left $j$ unmeasured.
This happens with probability $r_j$ and the weight of $\Omega$ excluding $j$ thus becomes $r_jP(\Omega)$.
Squaring the left-hand side, and using Cauchy--Schwarz inequality and multiplying by $r_j$, we obtain
$r_j F_{ij}^2\prod_{k\ne i,j}(1-e^g r_k^2)
\le \sum_{\Omega,z}r_jP(\Omega)p_z\abs{G^z_{ij}}^2
=\E\bigl[\one_{j\in E}\abs{G^z_{ij}}^2\bigr]$. 
By using a common erasure set, we ensure that for each realization of $E$ and $z$, all $G^z_{ij}$ with $j\in E$ belong to the same one-body density matrix of $\ket{\psi_z}$.
By Pauli exclusion, all eigenvalues of $G^z$ lie between zero and one, so $(G^z)^2\preceq G^z$ and hence $\sum_{j\in E}\abs{G^z_{ij}}^2\le G^z_{ii}(1-G^z_{ii})\le\tfrac14$.
Summing over $j\ne i$, we obtain
\begin{equation}\label{eq:row_master}
    \sum_{j\ne i} r_jF_{ij}^2\prod_{k\ne i,j}\bigl(1-e^gr_k^2\bigr)\le\E\Biggl[\sum_{j\in E}\abs{G^z_{ij}}^2\Biggr]\le\frac14.
\end{equation}
To obtain the strongest bound from Eq.~\eqref{eq:row_master}, we optimize over the erasure probabilities $r_j$. 
We can impose the normalization $\sum_{k\ne i}e^g r_k^2=1/2$ such that each product in Eq.~\eqref{eq:row_master} is at least $1/2$, leaving $\sum_{j\ne i}r_jF_{ij}^2\leq 1/2$. 
Under this normalization, the Cauchy--Schwarz inequality implies that the left-hand side is maximized by choosing $r_j\propto F_{ij}^2$.
A straightforward calculation with this normalization then yields $\sum_{j\ne i}F_{ij}^4\leq e^g/2$.

For a general onsite odd operator
$O_i=a_i c_i+b_i c_i^\dagger$ with $|a_i|,|b_i|\le1$,
expanding $A_{ij}$ gives at most four terms.
Each obeys the same bound since the dephasing channel is invariant under the particle--hole transformation. The triangle inequality then gives $C_g=4^4e^g/2=128\,e^g$. \qed

\paragraph{Implications and generalizations.}\label{sec:implications}\ssll
Since the obstruction comes directly from Pauli exclusion rather than from  the long-wavelength fluctuations behind Mermin--Wagner arguments~\cite{mermin1966}, Theorem 1 holds in any dimension. 
Eq.~\eqref{eq:thm_r1} also restricts how slowly correlations can decay on a $d$-dimensional lattice.
For a power law $F_{ij}\sim\abs{\vect{r}_i-\vect{r}_j}^{-\eta}$, convergence of $\sum_j F_{ij}^4$ requires $\eta>d/4$.
The same restriction also applies to $\Pone_{ij}\le F_{ij}$.

We can also relax the assumptions of onsite observables and independent onsite noise.
We prove in the SM~\cite{SM} that Theorem~\ref{thm:r1_main} extends, with a modified constant, to fermion-odd operators of bounded support.
We also allow Gaussian phase noise in a local fermion-parity eigenbasis.
The environment still records local configurations, but the noise can now be correlated over arbitrarily long distances, provided that its covariance matrix has bounded operator norm.
Moreover, a finite-depth parity-preserving local circuit applied after dephasing does not change the conclusion as it merely enlarges the support of each probe operator.
Finally, even though the purity of the initial state is not essential for excluding macroscopic order, we find that it suffices that the von Neumann entropy of the initial state satisfies
$S(\rho_0)=o(\sqrt{V})$~\cite{SM}.

\begin{table}[t]
\squeezetable
\renewcommand{\arraystretch}{1.25}
\caption{Results for fermion-odd observables on pure states in any dimension $d$, at fixed finite $g$ as $V\to\infty$. No correlator shows macroscopic order, which rules out single-fermion $U(1)$ and $\mathbb{Z}_2$ fermion-parity SWSSB; the last column restricts power-law decay $r^{-\eta}$. Here $C_g\propto e^g$, $\widetilde{C}_g=2\cosh g$, and FGS denotes pure fermionic Gaussian states, with exterior tail $T_g(R)$ and undephased one-body tail $\mathcal{T}_0(R)$.}
\label{tab:summary}
\begin{ruledtabular}
\begin{tabular}{@{}lll@{}}
Correlator & Bound & Allowed decay $r^{-\eta}$ \\
\colrule\noalign{\vskip 2pt}
$\Pone,F$ & $\sum_{j\ne i}F_{ij}^4\le C_g$ & $\eta>d/4$ \\
$\Ptwo$ & $\lmax\le\widetilde{C}_g$ & $\eta>d$ \\
$\Ptwo$ (FGS) & $T_g(R)\asymp_g\mathcal{T}_0(R)$ & same as clean $\mathcal{T}_0$ \\
\end{tabular}
\end{ruledtabular}
\end{table}

\paragraph{Rényi-2 correlator: bound and tail stability.}\label{sec:r2_tails}\ssll
While $\Pone$ and $F$ diagnose SWSSB directly, experiments and replica field theories mostly probe the R\'enyi-2 correlator $\Ptwo_{ij}=\Tr(\rho_gA_{ij}\rho_gA_{ij}^\dagger)/\Tr(\rho_g^2)$~\cite{fan2024,lee2023,sala2024,sun2025,su2025,wang2026experiment,sarma2026}.
Because the purity $\Tr(\rho_g^2)$ can decay exponentially with volume, Theorem~\ref{thm:r1_main} does not bound $\Ptwo_{ij}$, and in general mixed states $\Ptwo$ can order independently of $\Pone$~\cite{lessa2025,weinstein2025}. 
If we vectorize $\rho_g$ in the occupation basis and treat the two replicas as spin species $\up$ and $\dn$, we obtain the normalized pure state
\begin{equation}\label{eq:doubled}
    \ket{\Psi_g} \propto e^{-\frac{g}{2}\sum_{i\in\Lambda} (n_{i\up} - n_{i\dn})^2}\ket{\psi}_\up\otimes\ket{\psi^*}_\dn,
\end{equation}
with $\Ptwo_{ij} = \bra{\Psi_g}(A_{ij}\otimes A_{ij}^*)\ket{\Psi_g}$. 
At fixed particle number, Eq.~\eqref{eq:doubled} reduces to an onsite Jastrow state~\cite{jastrow1955, gutzwiller1963,su2025,sarmaXu2026inequality}, where macroscopic $\Ptwo$ order for $O_i = c_i$ is equivalent to onsite pair ODLRO.
For Fermi seas, such order has been found absent at finite strength $g$ in one-dimensional and variational studies~\cite{yokoyama1987,metzner1988,gebhard1988}.
We prove in the SM~\cite{SM} that the absence of order generalizes to any pure state $\ket{\psi}$ and any onsite fermion-odd operators $O_i$ with $\norm{O_i}_{\op} \le 1$. 
Essentially, using fermionic anticommutation, we can decompose $\Ptwo$ into a diagonal matrix minus a positive semidefinite one. 
So it is controlled by the former, yielding the volume-independent bound
\begin{equation}\label{eq:P2_bound}
    \lmax(\Ptwo) \le \widetilde C_g=2\cosh(g).
\end{equation}
Because $V^{-1}\sum_{i,j}\Ptwo_{ij}\le\lmax(\Ptwo)$ and $\Ptwo_{ij}\ge0$, this excludes macroscopic $\Ptwo$ order and, on a $d$-dimensional lattice, any power-law decay $\abs{\vect{r}_i-\vect{r}_j}^{-\eta}$ with $\eta\le d$.

Equation~\eqref{eq:P2_bound} still allows power laws with $\eta > d$, as proposed for decohered Laughlin states~\cite{wang2026fqh}. 
Could finite dephasing nonetheless shift clean decay exponents or drive a Berezinskii--Kosterlitz--Thouless-like transition? 
For pure fermionic Gaussian states, we find that neither occurs.
To see this, we find Eq.~\eqref{eq:doubled} admits a sign-free Hubbard--Stratonovich decoupling~\cite{hirsch1983}, turning $\Ptwo$ into a positive average over configurations of auxiliary fields $s\in \{\pm 1\}^{\Lambda}$~\cite{SM},
\begin{equation}\label{eq:pos_filter}
\Ptwo_{ij}=\E_s\Bigl[\abs{\bra{\psi_s}D_s^{-1}A_{ij}D_s\ket{\psi_s}}^2\Bigr],
\end{equation}
where $\ket{\psi_s}\propto D_s\ket{\psi}$ with the diagonal operator $D_s=e^{\frac{\lambda}{2}\sum_ks_kn_k}$ and $\cosh\lambda=e^g$.
For Gaussian $\ket{\psi}$, each $\ket{\psi_s}$ is again Gaussian, and $D_s^{-1}A_{ij}D_s$ changes $A_{ij}$ only at its endpoints.
On single-particle orbitals, $D_s$ acts as a diagonal matrix with bounded entries $e^{\pm\lambda/2}$ at finite $g$, so this local reweighting can neither generate slower tails nor wash out existing ones, as shown in the SM~\cite{SM}.
On a $d$-dimensional lattice in the thermodynamic limit, take $O_i=c_i$ at fixed $N$ or $O_i=\gamma_i$, and compare the exterior tail $T_g(R)=V^{-1}\sum_{\abs{\vect{r}_i-\vect{r}_j}>R}\Ptwo_{ij}$ with the undephased one-body tail $\mathcal{T}_0(R)=V^{-1}\sum_{\abs{\vect{r}_i-\vect{r}_j}>R}\bigl(\abs{\bra{\psi}c_i^\dagger c_j\ket{\psi}}^2+\abs{\bra{\psi}c_ic_j\ket{\psi}}^2\bigr)$. We find that whenever $\mathcal{T}_0(R)\asymp R^{-\beta}$ at large $R$,
\begin{equation}\label{eq:slater_tail}
    c_gR^{-\beta}\le T_g(R)\le c'_gR^{-\beta},\qquad 0<c_g\le c'_g<\infty,
\end{equation}
at any $0<g<\infty$, so shell averages of $\Ptwo_{ij}$ scale as $R^{-(d+\beta)}$. Fermi seas ($\beta=1$), two-dimensional Dirac semimetals ($\beta=2$), and gapless Bogoliubov--de Gennes (BdG) superconductors thus keep their undephased algebraic exponents at every finite $g$, while gapped bands, including Chern insulators, and gapped BdG states keep their faster-than-power-law decay~\cite{desCloizeaux1964,hastings2006,benzi2013}. 
Our tail-stability result implies that the power-law inter-replica pairing found in the fully dephased Chern insulator~\cite{sarma2025chern} is absent at any finite dephasing strength.
In addition, it also rules out the finite-$g$ macroscopic $\Ptwo$ order~\cite{sarma2026} and nested-Fermi-sea N\'eel order~\cite{sarmaXuWang2026} predicted by field theory.

\paragraph{Concluding remarks.}\label{sec:outlook}\ssll
Our finite-$g$ no-go theorem reconciles with the macroscopic $\Pone$ and $\Ptwo$ order found in completely dephased Fermi gases~\cite{sarma2026,su2025,wang2026experiment} because the thermodynamic and full-dephasing limits do not commute: 
taking $g\to\infty$ first describes projective occupation snapshots~\cite{wang2026experiment}, where fermionic signs drop out and macroscopic SWSSB can emerge, as for $\ket{\psi_{\mathrm{eq}}}$, whereas taking $V\to\infty$ first at fixed $g$ drives both $\lmax(\Pone)/V$ and $\lmax(\Ptwo)/V$ to zero. 
At finite $V$, Eqs.~\eqref{eq:lambda_r1} and \eqref{eq:P2_bound} require $g\ge\ln V- \mathcal  O(1)$ for macroscopic order. 
Conversely, for any definite-parity (including fixed-$N$) pure-state family, each correlator with macroscopic order at full dephasing retains it whenever $V e^{-g} = \mathcal O(1)$~\cite{SM}, fixing the finite-size crossover scale at $g = \ln V + \mathcal O(1)$.
Therefore, within field-theoretic description, the full-dephasing point is an unstable fixed point for both correlators: any residual coherence $e^{-g}>0$ is relevant there.

To conclude, our results reveal a fundamental constraint imposed by fermionic statistics on the emergence of mixed-state order. 
Remarkably, the obstruction for macroscopic R\'enyi-1 order is robust even against initial-state mixedness, provided that its von Neumann entropy satisfies $S(\rho_0)=o(\sqrt{V})$~\cite{SM}. 
We establish a qualitative distinction between fermionic and bosonic open quantum systems and identify the conditions under which fermionic SWSSB may emerge under density dephasing, including sufficiently large initial entropy~\cite{lessa2025,gu2025,wang2026experiment}, and dissipative dynamics that redistribute fermions~\cite{chen2024separability,chen2025syk,kim2024syk,medvedyeva2016,luschen2017,shu2026dynamical}. 
Although our bounds are sufficient to exclude macroscopic order, they are not necessarily optimal. 
Sharpening these bounds to establish more stringent constraints on the spatial decay of mixed-state correlations is an interesting direction for future work.
More broadly, viewing the fidelity correlator as an environment decoding a charge's phase from imperfect records gives replica-free access to the intrinsic SWSSB diagnostics, and may prove useful well beyond fermions.

\paragraph{Acknowledgments}\ssll 
The Flatiron Institute is a division of the Simons Foundation. 
Z.-Q.W.\ thanks the Google Antigravity team for complimentary access through its program for scientists.
GPT-6 Astra and GPT-6.2 Astra were used in deriving proofs of the main results, and Claude Opus 5.5 and Gemini Carbon in organizing and editing the manuscript.
We independently verified all mathematical arguments and take full responsibility for the results.
We also provide formal proofs~\footnote{See \href{https://github.com/Zhouquan-Wan/fermionic-swssb-lean}
{github.com/Zhouquan-Wan/fermionic-swssb-lean}
for proofs of Theorems~\ref{thm:r1_main},
S1, and S2
and Eqs.~\eqref{eq:P2_bound} and~\eqref{eq:slater_tail}.} in Lean~4 using mathlib~\cite{mathlib2020} and QICLean~\cite{LuTjoaCirac2026}.
\bibliography{references}

\clearpage
\onecolumngrid

\setcounter{secnumdepth}{3}
\setcounter{section}{0}
\setcounter{equation}{0}
\setcounter{page}{1}

\renewcommand{\thesection}{S\arabic{section}}
\renewcommand{\theequation}{S\arabic{equation}}
\renewcommand{\thepage}{S\arabic{page}}

\newcommand{\Phiup}{\Phi_{\up}}
\newcommand{\Phidn}{\Phi_{\dn}}
\newcommand{\pvec}{\bm{p}}
\newcommand{\qvec}{\bm{q}}
\newcommand{\Ufac}{U_{\mathrm{F}}}
\newcommand{\Ures}{U_{\mathrm{R}}}
\newcommand{\Wres}{W_{\mathrm{R}}}
\newcommand{\wres}{w_{\mathrm{R}}}
\newcommand{\rate}{\gamma}
\newcommand{\rownorm}[1]{\norm{#1}_{\mathrm{row},2}}
\newcommand{\colnorm}[1]{\norm{#1}_{\mathrm{col},2}}
\newcommand{\svdcut}{s_{\mathrm{cut}}}

\begin{center}
{\large\bfseries Supplemental Material for ``Absence of Fermionic Strong-to-Weak Symmetry Breaking under Finite Dephasing''}\\[6pt]
\end{center}

This Supplemental Material is organized into three sections following the main text:
\begin{itemize}
\item Section~\ref{sm:sec:r1} (R\'enyi-1 and fidelity bounds): We establish the basic correlator relations and the quantum-versus-erasure trace-norm bound (Lemma~\ref{sm:lem:s8_block_erasure}), completing the proof of Theorem~\ref{thm:r1_main}. We then extend the no-go theorem to general local fermion-odd probes, multi-mode Gaussian phase channels, shallow parity-preserving circuits, and low-entropy mixed inputs (Theorem~\ref{sm:thm:odd_general} and Lemma~\ref{sm:lem:entropy_row}).
\item Section~\ref{app:pairbounds} (Onsite R\'enyi-2 spectral bounds): We derive the R\'enyi-2 spectral bounds of Eq.~\eqref{eq:P2_bound} for onsite fermion-odd probes, obtain sharpened bounds for single-fermion hopping, and analyze the finite-size crossover at $g = \ln V + \mathcal O(1)$.
\item Section~\ref{app:tailproofs} (Integrated R\'enyi-2 tails): We derive the Ising Hubbard--Stratonovich representation in Eq.~\eqref{eq:pos_filter} and prove two-sided spatial tail stability (Theorem~\ref{thm:slatertail}) for both fixed-number Slater determinants and definite-parity fermionic Gaussian states.
\end{itemize}

Throughout this Supplemental Material, we denote the trace, Hilbert--Schmidt, and operator norms of a linear operator $B$ by $\norm{B}_1 = \Tr\sqrt{B^\dagger B}$, $\norm{B}_2 = (\Tr B^\dagger B)^{1/2}$, and $\norm{B}_{\op} = \max_{\norm{\ket{\phi}}=1}\norm{B\ket{\phi}} = \sqrt{\lmax(B^\dagger B)}$, respectively. 
Here $\lmax$ denotes the largest eigenvalue. 
An operator obeying $\norm{B}_{\op} \le 1$ is called a contraction, and for any invertible operator $W$ we write $\cond(W) = \norm{W}_{\op}\norm{W^{-1}}_{\op}$ for its condition number. 
For Hermitian operators, $A \preceq B$ (or $B \succeq A$) means that $B - A$ is positive semidefinite. 
Unless stated otherwise, entrywise complex conjugation ($B^*$) and transposition ($B^T$) are taken in the Fock occupation basis $\{\ket{X}\}$ (or in the fixed local parity basis in Sec.~\ref{sm:sub:s1_statement}). 
Finally, $\kket{B} = \sum_{X,Y} B_{XY}\ket{X}\otimes\ket{Y}$ denotes the vectorization of $B$ in two ordinary tensor copies of the Hilbert space, so that $\kket{\sqrt{\rho}}$ is the canonical purification of any density matrix $\rho$.

\section{R\'enyi-1 and Fidelity Bounds}\label{sm:sec:r1}

\subsection{Properties of correlators and purification relation}\label{sm:sub:s1_prelim}

\paragraph{Basic properties of $\Pone$ and $F$, and proof of Eq.~\eqref{eq:sandwich}.}
Let $\rho$ be any density matrix on the finite-dimensional fermionic Fock space $\mathcal{F}$ with positive square root $\sqrt{\rho}$ ($\Tr\rho = 1$), and let $\{O_i\}_{i=1}^M$ be arbitrary operators satisfying $\norm{O_i}_{\op} \le 1$ (i.e., contractions), so that $A_{ij} := O_i^\dagger O_j$ also obeys $\norm{A_{ij}}_{\op} \le 1$.
Defining the positive semidefinite operators $X_i := O_i \sqrt{\rho}\, O_i^\dagger \succeq 0$, cyclicity of the trace expresses $\Pone$ as their Hilbert--Schmidt Gram matrix:
\begin{equation}
    \Pone_{ij} = \Tr\bigl(\sqrt{\rho}\, O_i^\dagger O_j \sqrt{\rho}\, O_j^\dagger O_i\bigr) = \Tr(X_i X_j) = \Tr(X_i^{1/2} X_j X_i^{1/2}) \ge 0.
\end{equation}
Since $\sum_{i,j=1}^M a_i^* a_j \Pone_{ij} = \Tr\bigl[(\sum_i a_i X_i)^\dagger(\sum_j a_j X_j)\bigr] \ge 0$, the matrix $\Pone$ is real symmetric, entrywise nonnegative, and positive semidefinite ($\Pone \succeq 0$). 
Similarly, because $A_{ji} = A_{ij}^\dagger$ gives $\sqrt{\rho}\, A_{ji} \sqrt{\rho} = (\sqrt{\rho}\, A_{ij} \sqrt{\rho})^\dagger$ and taking the adjoint preserves singular values, $F_{ij} = \norm{\sqrt{\rho}\, A_{ij} \sqrt{\rho}}_1$ is also real symmetric and entrywise nonnegative ($F_{ji} = F_{ij} \ge 0$), though not positive semidefinite in general. 
Finally, for any real symmetric matrix $S$ with nonnegative entries $S_{ij} \ge 0$, Gershgorin's theorem bounds its largest eigenvalue by the maximum row sum, $\lmax(S) \le \max_i\sum_j S_{ij}$, which applies to both $\Pone$ and $F$.

To prove Eq.~\eqref{eq:sandwich}, recall that the trace norm satisfies $\norm{B}_1 = \max_{\norm{W}_{\op}\le 1}\abs{\Tr(WB)}$, where the maximum is attained by a unitary $W$ via polar decomposition~\cite{bhatia1997,watrous2018}. 
Setting $B = \sqrt{\rho}\, A_{ij} \sqrt{\rho}$ and choosing the contraction $W = A_{ij}^\dagger$ immediately gives $\Pone_{ij} = \Tr(A_{ij}^\dagger \sqrt{\rho}\, A_{ij} \sqrt{\rho}) \le F_{ij}$. 
Conversely, let $W$ be a unitary attaining $F_{ij} = \abs{\Tr(W \sqrt{\rho}\, A_{ij} \sqrt{\rho})}$. Splitting $\sqrt{\rho} = \rho^{1/4}\rho^{1/4}$ and applying the Cauchy--Schwarz inequality $\abs{\Tr(XY)} \le \norm{X}_2\norm{Y}_2$ yields~\cite{liu2025wightman,weinstein2025}
\begin{equation}\label{sm:eq:sandwich_proof}
    F_{ij} = \bigl\lvert\Tr\bigl[(\rho^{1/4} W \rho^{1/4})(\rho^{1/4} A_{ij} \rho^{1/4})\bigr]\bigr\rvert \le \norm{\rho^{1/4} W \rho^{1/4}}_2\,\norm{\rho^{1/4} A_{ij} \rho^{1/4}}_2 \le \sqrt{\Pone_{ij}}.
\end{equation}
Here the second factor satisfies $\norm{\rho^{1/4} A_{ij} \rho^{1/4}}_2^2 = \Tr(\sqrt{\rho}\, A_{ij}^\dagger \sqrt{\rho}\, A_{ij}) = \Pone_{ij}$, while Cauchy--Schwarz and the unitarity of $W$ bound the first factor by $\norm{\rho^{1/4} W \rho^{1/4}}_2^2 = \Tr(\sqrt{\rho}\, W^\dagger \sqrt{\rho}\, W) \le \norm{\sqrt{\rho}}_2\norm{W^\dagger \sqrt{\rho}\, W}_2 = \Tr\rho = 1$. 
Combining $\Pone_{ij} \le F_{ij}$ with the square of Eq.~\eqref{sm:eq:sandwich_proof} gives $F_{ij}^2 \le \Pone_{ij} \le F_{ij}$; in particular, $F_{ij}^2 \le F_{ij}$ implies $F_{ij} \le 1$, establishing Eq.~\eqref{eq:sandwich}.
Moreover, for a unit eigenvector $v \ge 0$ of $F$ attaining $\lmax(F)$, Cauchy--Schwarz gives $\lmax(F)^2 = (\sum_{i,j} v_i v_j F_{ij})^2 \le (\sum_i v_i)^2\sum_{i,j} v_i v_j F_{ij}^2 \le M\lmax(\Pone)$, while $\lmax(\Pone) \le \lmax(F)$.
Here $M$ denotes the dimension of the matrix.

\paragraph{Pure-state $\mathcal O(1)$ bound for anticommuting fermion-odd probes.}
At $g = 0$, the state $\rho_0 = \proj{\psi}$ is pure (allowing particle-number fluctuations) and $\Pone_{ij}(\rho_0) = \abs{\bra{\psi}O_i^\dagger O_j\ket{\psi}}^2$. Suppose $\{O_i\}_{i=1}^M$ are fermion-odd contractions ($\{(-1)^{\hat{N}}, O_i\} = 0$, $\norm{O_i}_{\op} \le 1$) supported on pairwise disjoint mode sets, such as onsite odd probes. Because fermion-odd operators on disjoint mode sets anticommute, $\{O_j, O_k^\dagger\} = 0$ for $j \ne k$, while $\norm{O_j}_{\op} \le 1$ gives $O_j^\dagger O_j \preceq I$ and $O_j O_j^\dagger \preceq I$, so $\{O_j, O_j^\dagger\} = O_j O_j^\dagger + O_j^\dagger O_j \preceq 2I$. Fixing $i$ and setting $B := \sum_{j\ne i} v_j O_j$ for complex coefficients $(v_j)_{j\ne i}$, we use $0 \preceq B^\dagger B \preceq B^\dagger B + B B^\dagger = \{B, B^\dagger\}$ and the vanishing of all $j \ne k$ cross terms to obtain
\begin{equation}\label{sm:eq:anticomm_norm}
\norm{B}_{\op}^2 = \norm{B^\dagger B}_{\op} \le \norm{\{B, B^\dagger\}}_{\op} = \biggl\lVert\sum_{j\ne i}\abs{v_j}^2\{O_j, O_j^\dagger\}\biggr\rVert_{\op} \le 2\sum_{j\ne i}\abs{v_j}^2.
\end{equation}
Hence $\abs{\sum_{j\ne i} v_j\bra{\psi}O_i^\dagger O_j\ket{\psi}} = \abs{\bra{\psi}O_i^\dagger B\ket{\psi}} \le \norm{O_i}_{\op}\norm{B}_{\op} \le \sqrt{2}\,(\sum_{j\ne i}\abs{v_j}^2)^{1/2}$. Choosing $v_j = \bra{\psi}O_i^\dagger O_j\ket{\psi}^*$ yields $\sum_{j\ne i}\Pone_{ij}(\rho_0) = \sum_{j\ne i}\abs{\bra{\psi}O_i^\dagger O_j\ket{\psi}}^2 \le 2$ (for $O_i = c_i$, Pauli exclusion $0 \preceq G \preceq I$ on $G_{ij} = \bra{\psi}c_i^\dagger c_j\ket{\psi}$ sharpens this sum to $\nu_i(1-\nu_i) \le \frac{1}{4}$, where $\nu_i = \bra{\psi}n_i\ket{\psi}$). Together with $\Pone_{ii}(\rho_0) \le 1$, every row sum of $\Pone(\rho_0)$ is at most $3$, giving $\lmax(\Pone(\rho_0)) \le 3 = \mathcal O(1)$ across all pure states.

\paragraph{Purification relation and proof of Eq.~\eqref{eq:F_decoder}.}
For any $\rho \succeq 0$, linear operator $A$, and purification $\ket{\Psi} \in \mathcal{F}\otimes\mathcal{H}_{\mathrm{env}}$ with $\rho = \Tr_{\mathrm{env}}\proj{\Psi}$, diagonalize $\rho = \sum_{\alpha=1}^r p_\alpha\proj{u_\alpha}$ on its support ($p_\alpha > 0$, $\braket{u_\beta}{u_\alpha} = \delta_{\alpha\beta}$). Then $\ket{v_\alpha} := p_\alpha^{-1/2}(\bra{u_\alpha}\otimes I_{\mathrm{env}})\ket{\Psi}$ ($1 \le \alpha \le r$) are orthonormal in $\mathcal{H}_{\mathrm{env}}$ and $\ket{\Psi} = \sum_{\alpha=1}^r \sqrt{p_\alpha}\ket{u_\alpha}\otimes\ket{v_\alpha}$. 
In the orthonormal bases $\{\ket{v_\alpha}\}$ and $\{\ket{u_\alpha}\}$, the $r\times r$ support matrix of $\Tr_{\mathrm{f}}[(A\otimes I_{\mathrm{env}})\proj{\Psi}] = \sum_{\alpha,\beta=1}^r \sqrt{p_\alpha p_\beta}\bra{u_\beta}A\ket{u_\alpha}\ketbra{v_\alpha}{v_\beta}$ is the exact transpose of that of $\sqrt{\rho}\,A\sqrt{\rho} = \sum_{\alpha,\beta=1}^r \sqrt{p_\beta p_\alpha}\bra{u_\beta}A\ket{u_\alpha}\ketbra{u_\beta}{u_\alpha}$, padded with zeros on orthogonal complements. 
Since transposition and zero-padding preserve singular values,
\begin{equation}\label{sm:eq:ptrace_lemma}
    F_A(\rho) := \norm{\sqrt{\rho}\,A\sqrt{\rho}}_1 = \Bigl\lVert\Tr_{\mathrm{f}}\bigl[(A\otimes I_{\mathrm{env}})\proj{\Psi}\bigr]\Bigr\rVert_1,
\end{equation}
which by trace-norm duality, $\norm{Z}_1=\max_U\abs{\Tr(UZ)}$, is equivalent to Eq.~\eqref{eq:F_decoder}.

\paragraph{Channel monotonicity of root fidelity.}
Writing $f(B,C) := \norm{\sqrt{B}\sqrt{C}}_1$ ($B,C \succeq 0$), the operators $X := \sqrt{\rho}\,A\sqrt{\rho}$ and $Y := \sqrt{\rho}\sqrt{A\rho A^\dagger}$ satisfy $XX^\dagger = \sqrt{\rho}\,A\rho A^\dagger\sqrt{\rho} = YY^\dagger$, so $F_A(\rho) = f(\rho, A\rho A^\dagger)$. For nonzero $B,C \succeq 0$, polar decomposition gives a unitary $U$ with $f(B,C) = \Tr(\sqrt{B}\sqrt{C}\,U)$~\cite{uhlmann1976}, so $\ket{u} := \kket{\sqrt{B}}$ and $\ket{v} := \kket{\sqrt{C}\,U}$ purify $B$ and $C$ with $\braket{u}{v} = f(B,C)$. For any trace-preserving completely positive map $\mathcal{N}(\sigma) = \Tr_{\mathrm{env}}(V_{\mathrm{St}}\sigma V_{\mathrm{St}}^\dagger)$ with Stinespring isometry $V_{\mathrm{St}}$~\cite{watrous2018}, $(V_{\mathrm{St}}\otimes I_{\mathrm{ref}})\ket{u}$ and $(V_{\mathrm{St}}\otimes I_{\mathrm{ref}})\ket{v}$ purify $\mathcal{N}(B)$ and $\mathcal{N}(C)$ with the same overlap, yielding Uhlmann monotonicity
\begin{equation}\label{sm:eq:fidelity_mono}
f(B,C) \le f\bigl(\mathcal{N}(B), \mathcal{N}(C)\bigr).
\end{equation}

\subsection{Replacing quantum records by partially erased classical records}\label{sm:sub:s1_erasure}

We next prove a generalized record-erasure inequality that includes Eq.~\eqref{eq:bit_lemma} of the main text and serves as a lemma for the generalized no-go theorem (Theorem~\ref{sm:thm:odd_general}).

\begin{slemma}[Record-erasure inequality]\label{sm:lem:s8_block_erasure}
Let $\{\ket{e_x}\}$ be $d \ge 2$ normalized states of a bath register satisfying $\abs{\braket{e_x}{e_y}} \ge \delta > 0$ for all $x, y$, and set $\eta_x := \proj{e_x}$. For any operators $\{H_x\}$ on a finite-dimensional Hilbert space, define the quantum-record, perfect-record, and unrecorded norms
\begin{equation}
    q := \biggl\lVert\sum_x \eta_x \otimes H_x\biggr\rVert_1, \qquad
    m := \sum_x \norm{H_x}_1, \qquad
    h := \biggl\lVert\sum_x H_x\biggr\rVert_1.
\end{equation}
Taking $\epsilon = \delta$ for $d = 2$ and $\epsilon = \delta/d^2$ in general (or any smaller $\epsilon > 0$), we have $h \le q \le m$,
\begin{equation}\label{sm:eq:ellipse}
    q^2 + \epsilon^2(m - h)^2 \le m^2,
\end{equation}
and for every erasure probability $0 \le r < \epsilon$,
\begin{equation}\label{sm:eq:s8_block_erasure}
    q\sqrt{1 - r^2/\epsilon^2} \le (1 - r)m + r h = \biggl\lVert\sum_x \xi_x \otimes H_x\biggr\rVert_1,
\end{equation}
where $\xi_x := (1 - r)\proj{x} + r\proj{\varnothing}$ is the partially erased bath state formed from orthonormal states $\{\ket{x}\} \cup \{\ket{\varnothing}\}$. In particular, at $d = 2$ and $\delta = e^{-g/2}$, Eqs.~\eqref{sm:eq:ellipse}--\eqref{sm:eq:s8_block_erasure} yield $q^2 + e^{-g}(m - h)^2 \le m^2$ and Eq.~\eqref{eq:bit_lemma} of the main text.
\end{slemma}

\begin{proof}
First, $q \le \sum_x \norm{\eta_x}_1\norm{H_x}_1 = m$ by the triangle inequality, while restricting $\norm{Z}_1 = \max_{\norm{U}_{\op}\le 1}\abs{\Tr(UZ)}$ for $Z = \sum_x \eta_x\otimes H_x$ to bath-trivial operators $U = I_{\mathrm{bath}}\otimes W$ ($\norm{W}_{\op} \le 1$, using $\Tr_{\mathrm{bath}}(\eta_x) = \braket{e_x}{e_x} = 1$) gives $q \ge \max_{\norm{W}_{\op}\le 1}\abs{\Tr(W\sum_x H_x)} = h$. 
Assume $m > 0$, and note that proving Eqs.~\eqref{sm:eq:ellipse}--\eqref{sm:eq:s8_block_erasure} for $\epsilon = \delta$ ($d = 2$) and $\epsilon = \delta/d^2$ ($d \ge 2$) implies them for any smaller $\epsilon > 0$. 
Moreover, replacing each $H_x$ by the Hermitian matrix $\bigl(\begin{smallmatrix} 0 & H_x \\ H_x^\dagger & 0 \end{smallmatrix}\bigr)$ doubles $(q, m, h)$, so we may assume $H_x = H_x^\dagger$.

\emph{Step 1 (Positive--negative split).} Diagonalizing each Hermitian $H_x$, split its positive and negative eigenspaces as $H_x = B_x - C_x$ with $B_x, C_x \succeq 0$, $B_x C_x = 0$, and $\Tr(B_x + C_x) = \norm{H_x}_1$~\cite{helstrom1969}. 
Define
\[
    B := \sum_x B_x, \qquad C := \sum_x C_x, \qquad B' := \sum_x \eta_x\otimes B_x, \qquad C' := \sum_x \eta_x\otimes C_x,
\]
so that $\Tr(B + C) = \Tr(B' + C') = m$, $\norm{B - C}_1 = h$, and $\norm{B' - C'}_1 = q$. Equation~\eqref{sm:eq:ellipse} will follow from the chain
\[
m - h \le 2f(B, C) \le \frac{2}{\epsilon}f(B', C') \le \frac{1}{\epsilon}\sqrt{m^2 - q^2},
\]
where $f(X,Y) = \norm{\sqrt{X}\sqrt{Y}}_1$ is the root fidelity.

\emph{Step 2 (Fuchs--van de Graaf bounds).} For any two density matrices $\rho, \sigma$, the trace distance $T = \frac{1}{2}\norm{\rho - \sigma}_1$ and root fidelity $f = f(\rho, \sigma)$ obey the Fuchs--van de Graaf inequalities $1 - T \le f$ and $T^2 + f^2 \le 1$~\cite{fuchs1999,watrous2018}. 
Applying both bounds to the normalized block states $\rho = \frac{1}{m}(B\oplus C)$ and $\sigma = \frac{1}{m}(C\oplus B)$---for which $T = \norm{B - C}_1/m$ and $f = 2f(B, C)/m$---immediately gives
\begin{equation}\label{sm:eq:unnorm_fvdg}
    m - \norm{B - C}_1 \le 2f(B, C), \qquad \norm{B - C}_1^2 + 4f(B, C)^2 \le m^2.
\end{equation}
Evaluating the first inequality on $(B, C)$ and the second on $(B', C')$ yields $m - h \le 2f(B, C)$ and $2f(B', C') \le \sqrt{m^2 - q^2}$.

\emph{Step 3 (Bath overlap and erasure bound).} To show $\epsilon f(B, C) \le f(B', C')$, form the $1\times d$ block rows $L = (\sqrt{B_x})_x$ and $R = (\sqrt{C_x})_x$, so $LL^\dagger = B$ and $RR^\dagger = C$. Because $(L^\dagger R)(L^\dagger R)^\dagger = L^\dagger C L$ has the same nonzero eigenvalues as $\sqrt{C}B\sqrt{C}$, we have $f(B, C) = \norm{M}_1$ for the $d\times d$ block matrix $M := L^\dagger R$. Likewise, replacing $\sqrt{B_x}, \sqrt{C_x}$ by $\ket{e_x}\otimes\sqrt{B_x}, \ket{e_x}\otimes\sqrt{C_x}$ gives $f(B', C') = \norm{M'}_1$, where $M$ and $M'$ have $(x,y)$ blocks
\begin{equation}
M_{xy} = \sqrt{B_x}\sqrt{C_y}, \qquad M'_{xy} = \braket{e_x}{e_y}\,M_{xy}.
\end{equation}
Crucially, $B_x C_x = 0$ forces every diagonal block to vanish ($M_{xx} = M'_{xx} = 0$). At $d = 2$ ($x \in \{0,1\}$),
\[
M = \begin{pmatrix} 0 & \sqrt{B_0}\sqrt{C_1} \\ \sqrt{B_1}\sqrt{C_0} & 0 \end{pmatrix}, \qquad
M' = \begin{pmatrix} 0 & \braket{e_0}{e_1}\sqrt{B_0}\sqrt{C_1} \\ \braket{e_1}{e_0}\sqrt{B_1}\sqrt{C_0} & 0 \end{pmatrix};
\]
absorbing the phase of $\braket{e_0}{e_1}$ into $\ket{e_1}$ gives $M' = \abs{\braket{e_0}{e_1}}M$, so $f(B', C') = \abs{\braket{e_0}{e_1}}\,f(B, C) \ge \delta f(B, C)$ ($\epsilon = \delta$). For general $d \ge 2$, each off-diagonal block obeys $\norm{M_{xy}}_1 = \abs{\braket{e_x}{e_y}}^{-1}\norm{M'_{xy}}_1 \le \delta^{-1}\norm{M'}_1$; summing over the $d(d - 1) < d^2$ off-diagonal blocks via the triangle inequality gives $f(B, C) = \norm{M}_1 \le \delta^{-1} d^2\norm{M'}_1 = \epsilon^{-1} f(B', C')$ ($\epsilon = \delta/d^2$).

Combining Steps~2 and~3 yields $m - h \le \epsilon^{-1}\sqrt{m^2 - q^2}$, proving Eq.~\eqref{sm:eq:ellipse}. Finally, Cauchy--Schwarz on $(q, \epsilon(m - h))$ and $(\sqrt{1 - r^2/\epsilon^2},\, r/\epsilon)$ gives $q\sqrt{1 - r^2/\epsilon^2} \le (1 - r)m + r h$, which equals $\norm{\sum_x \xi_x\otimes H_x}_1$ because the orthogonal states $\{\ket{x}\} \cup \{\ket{\varnothing}\}$ decompose $\sum_x \xi_x\otimes H_x = \bigl[\bigoplus_x \proj{x}\otimes(1 - r)H_x\bigr] \oplus \bigl[\proj{\varnothing}\otimes r\sum_x H_x\bigr]$ into orthogonal blocks.
\end{proof}

\subsection{Generalized no-go theorem}\label{sm:sub:s1_statement}

We extend Theorem~\ref{thm:r1_main} to local fermion-odd probes, correlated Gaussian phase noise, shallow parity-preserving circuits, and mixed initial states. Group the fermion modes into disjoint local cells, such as unit cells carrying spin and orbital degrees of freedom, each of Hilbert-space dimension at most $d_{\mathrm{cell}}$. 
Fixing a fermion-parity eigenbasis on each cell (such as the local occupation basis) defines the many-body product basis $\{\ket{X}\}$. Both the probes and the dephasing jump operators are assumed local with a common bound $\ell_{\mathrm{max}}$ uniform in system size: each operator acts on at most $\ell_{\mathrm{max}}$ cells, and each cell belongs to at most $\ell_{\mathrm{max}}$ operator supports. 
Specifically, we consider $M \ge 1$ local fermion-odd probes $O_1,\ldots,O_M$ (e.g., single-fermion, Majorana, or composite odd-fermion operators) normalized by $\norm{O_i}_{\op} \le 1$, i.e., fermion-odd contractions.

For the noise, consider Markovian dephasing $\partial_t\rho = -\tfrac{1}{2}\sum_{\alpha,\beta}\Gamma_{\alpha\beta}[L_\alpha, [L_\beta, \rho]]$ generated by local Hermitian jump operators $L_\alpha$ diagonal in $\{\ket{X}\}$, such as local density or spin operators. 
Each $L_\alpha$ is normalized by $\norm{L_\alpha}_{\op} \le 1$, acts on a local patch of cells $S_\alpha := \supp(L_\alpha)$, and has eigenvalues $L_\alpha\ket{X} = \ell_\alpha(X_\alpha)\ket{X}$ depending only on $X_\alpha := X|_{S_\alpha}$. 
While each $L_\alpha$ is local, the real symmetric rate matrix $\Gamma \succeq 0$ may have long-range spatial correlations. 
Setting $\theta_{\alpha,a} = \zeta_\alpha\ell_\alpha(a)$ with $\zeta \sim \mathcal{N}(0, t\Gamma)$ rewrites the time-$t$ evolution as the Gaussian phase channel
\begin{equation}\label{sm:eq:G_channel}
    \rho = \mathcal{G}_\Sigma(\rho_0) = \E_\theta\bigl[U_\theta\rho_0 U_\theta^\dagger\bigr], \qquad
    U_\theta\ket{X} = \exp\Bigl(\ii\sum_\alpha \theta_{\alpha,X_\alpha}\Bigr)\ket{X}, \qquad
    0 \preceq \Sigma \preceq g_{\max} I,
\end{equation}
where the centered real Gaussian field $\theta = (\theta_{\alpha,a})$ has covariance $\Sigma_{(\alpha,a),(\beta,b)} := \E[\theta_{\alpha,a}\theta_{\beta,b}] = t\Gamma_{\alpha\beta}\,\ell_\alpha(a)\ell_\beta(b)$, obeying $\lmax(\Sigma) \le d_{\mathrm{cell}}^{\ell_{\mathrm{max}}}\lmax(t\Gamma) \le g_{\max} < \infty$ whenever $\lmax(t\Gamma)$ is uniformly bounded. 
The theorem below allows any covariance \(0\preceq\Sigma\preceq g_{\max}I\). The corresponding channel is realized by taking the local configuration projectors on each patch as jump operators, with integrated rate matrix \(\Sigma\).

Shallow parity-preserving circuits before or after dephasing are absorbed directly into this setting: a circuit before $\mathcal{G}_\Sigma$ simply redefines $\rho_0$ without changing its von Neumann entropy, whereas a circuit $U_{\mathrm{cir}}$ after $\mathcal{G}_\Sigma$ can be pulled back onto the probes ($O_i \mapsto U_{\mathrm{cir}}^\dagger O_i U_{\mathrm{cir}}$) by unitary invariance of $\Pone$ and $F$ in Eq.~\eqref{eq:P1_F_def}. For depth $D_{\mathrm{cir}}$ and gates on at most $\ell_{\mathrm{gate}}$ cells, both the support size and the number of probe supports meeting any cell grow by at most a factor $\ell_{\mathrm{gate}}^{D_{\mathrm{cir}}}$, which only rescales $\ell_{\mathrm{max}}$.

\begin{stheorem}[Generalized R\'enyi-1 and fidelity no-go theorem]\label{sm:thm:odd_general}
Evaluate $\Pone$ and $F$ in Eq.~\eqref{eq:P1_F_def} on $\rho = \mathcal{G}_\Sigma(\rho_0)$. There exists a constant $C$ depending only on $(d_{\mathrm{cell}}, \ell_{\mathrm{max}}, g_{\max})$ such that, for any input $\rho_0$ with von Neumann entropy $S(\rho_0) = -\Tr(\rho_0\ln\rho_0)$,
\begin{equation}\label{sm:eq:pure_general}
    \max_i\sum_{j=1}^M (\Pone_{ij})^4
    \le \max_i\sum_{j=1}^M F_{ij}^4
    \le C\bigl[1 + \sqrt{M}\,S(\rho_0)\bigr].
\end{equation}
Consequently,
\begin{equation}\label{sm:eq:mixed_general}
    \frac{\lmax(\Pone)}{M} \le \frac{\lmax(F)}{M}
    \le C^{1/4}\left(\frac{1}{M} + \frac{S(\rho_0)}{\sqrt{M}}\right)^{1/4}.
\end{equation}
For pure inputs, setting $S(\rho_0) = 0$ gives a uniformly bounded fourth moment for each row and $\lmax(F) = \mathcal{O}(M^{3/4})$. More generally, $S(\rho_0) = o(\sqrt{M})$ excludes macroscopic R\'enyi-1 and fidelity order as $M \to \infty$.
\end{stheorem}

\begin{proof}[Proof of Theorem~\ref{sm:thm:odd_general}]\label{sm:sub:s1_proof}
Compared with Theorem~\ref{thm:r1_main}, the noise patches can overlap and their phases can be correlated. We first introduce ancillas to separate the overlapping patches, then use root-fidelity monotonicity to make the noise independent, and finally apply the record-erasure and entropy bounds.

\textbf{Step 1 (Ancilla registers for overlapping patches).} When patches $S_\alpha$ overlap, their phase noises act on shared cells and cannot be grouped into disjoint blocks; to separate them onto disjoint tensor factors, attach to each patch $\alpha$ an ancilla (``tag'') register with orthonormal basis $\{\ket{a}_\alpha\}$ indexed by the local configurations of $S_\alpha$. 
Starting from a fixed basis state $\ket{0}_\alpha$, let the controlled unitary $W_\alpha$ map $\ket{X}\ket{0}_\alpha \mapsto \ket{X}\ket{X_\alpha}_\alpha$.
Because the controls are diagonal in $\{\ket{X}\}$ and the target tags are distinct tensor factors, all $W_\alpha$ commute even when patches overlap; moreover, since $\{\ket{X}\}$ is a cell-parity eigenbasis, the local configuration controls are fermion-even, so $W = \prod_\alpha W_\alpha$ preserves fermion parity and prepares
\begin{equation}\label{sm:eq:tag_encoding}
    W\ket{X,\mathbf{0}} = \ket{X}\bigotimes_\alpha\ket{X_\alpha}_\alpha, \qquad
    \sigma = W(\rho_0\otimes\proj{\mathbf{0}})W^\dagger, \qquad S(\sigma) = S(\rho_0).
\end{equation}
On the tag space, define the phase unitary and Gaussian phase channel
\begin{equation}\label{sm:eq:G_tag}
    U_\theta^{\mathrm{tag}}\bigotimes_\alpha\ket{a_\alpha}_\alpha
    := \exp\Bigl(\ii\sum_\alpha\theta_{\alpha,a_\alpha}\Bigr)\bigotimes_\alpha\ket{a_\alpha}_\alpha, \qquad
    \widetilde{\rho} := \mathcal{G}_\Sigma^{\mathrm{tag}}(\sigma)
    = \E_\theta\bigl[U_\theta^{\mathrm{tag}}\sigma(U_\theta^{\mathrm{tag}})^\dagger\bigr].
\end{equation}
Because $U_\theta^{\mathrm{tag}}$ is diagonal in the tag basis, it attaches the phase $\exp\bigl(\ii\sum_\alpha\theta_{\alpha,X_\alpha}\bigr)$ to $W\ket{X,\mathbf{0}}$ without altering the copied labels $\ket{X_\alpha}_\alpha$, so $W^\dagger$ uncomputes all tags back to $\ket{\mathbf{0}}$:
\begin{equation}\label{sm:eq:tag_uncompute}
    W^\dagger U_\theta^{\mathrm{tag}} W\ket{X,\mathbf{0}} = (U_\theta\ket{X})\otimes\ket{\mathbf{0}}, \qquad
    \widetilde{\rho} = W\bigl[\mathcal{G}_\Sigma(\rho_0)\otimes\proj{\mathbf{0}}\bigr]W^\dagger.
\end{equation}
Defining the dressed fermion-odd contractions $\widetilde{O}_i := W(O_i\otimes I_{\mathrm{tag}})W^\dagger$, unitary invariance of $\Pone$ and $F$ (together with $\proj{\mathbf{0}}I_{\mathrm{tag}} = \proj{\mathbf{0}}$) implies that $\Pone$ and $F$ for $\{O_i\}$ on $\mathcal{G}_\Sigma(\rho_0)$ are identical to those for $\{\widetilde{O}_i\}$ on $\widetilde{\rho}$. 
Proving Theorem~\ref{sm:thm:odd_general} therefore reduces to this enlarged fermion--tag space, where the input entropy $S(\sigma) = S(\rho_0)$ is unchanged and the noise patches of $\mathcal{G}_\Sigma^{\mathrm{tag}}$ are now disjoint tag registers.

Moreover, the dressed probes $\{\widetilde{O}_i\}$ remain local in this enlarged space. Whenever $S_\alpha\cap\supp(O_i) = \varnothing$, the fermion-even control of $W_\alpha$ acts outside $\supp(O_i)$, so $W_\alpha$ commutes with $O_i\otimes I_{\mathrm{tag}}$ and cancels in $\widetilde{O}_i$. Since $\supp(O_i)$ meets at most $\ell_{\mathrm{max}}^2$ patches, $\widetilde{O}_i$ acts on at most $\ell_{\mathrm{max}}^2$ tags and $\ell_{\mathrm{max}} + \ell_{\mathrm{max}}^3$ cells. Conversely, each patch $S_\alpha$ meets at most $\ell_{\mathrm{max}}^2$ supports $\supp(O_i)$, so tag $\alpha$ belongs to at most $\ell_{\mathrm{max}}^2$ dressed supports $\supp(\widetilde{O}_i)$, while each cell belongs directly to at most $\ell_{\mathrm{max}}$ supports $\supp(O_i)$ and via an overlapping patch to at most $\ell_{\mathrm{max}}^3$ more. 
Setting $\widetilde{\ell}_{\max} := \ell_{\mathrm{max}} + \ell_{\mathrm{max}}^2 + \ell_{\mathrm{max}}^3$, each $\supp(\widetilde{O}_i)$ contains at most $\widetilde{\ell}_{\max}$ cells and tags in total, and each cell or tag belongs to at most $\widetilde{\ell}_{\max}$ dressed supports.

\textbf{Step 2 (Disjoint probe blocks and noise decoupling).} Fix a probe index $i$. 
By Step~1, each $\supp(\widetilde{O}_j)$ overlaps fewer than $\widetilde{\ell}_{\max}^2$ other dressed supports, so at most $\widetilde{\ell}_{\max}^2$ probes $j$, including $j = i$, meet $\supp(\widetilde{O}_i)$ and contribute at most $\widetilde{\ell}_{\max}^2$ to Eq.~\eqref{sm:eq:pure_general} via $F_{ij} \le 1$. Partition the remaining probes into at most $\widetilde{\ell}_{\max}^2$ subsets $\mathcal{C}$ such that within each $\mathcal{C}$, the supports $B_i := \supp(\widetilde{O}_i)$ and $\{B_j := \supp(\widetilde{O}_j)\}_{j\in\mathcal{C}}$ are pairwise disjoint; then $\widetilde{O}_i$ and $\{\widetilde{O}_j\}_{j\in\mathcal{C}}$ act on separate blocks just like single-site probes in Theorem~\ref{thm:r1_main}. Each cell has dimension at most $d_{\mathrm{cell}}$, and each tag $\alpha$ indexes the configurations of $S_\alpha$ and thus has dimension at most $d_{\mathrm{cell}}^{\ell_{\mathrm{max}}}$. Since every block $B_m$ with $m \in \{i\}\cup\mathcal{C}$ contains at most $\ell_{\mathrm{max}} + \ell_{\mathrm{max}}^3$ cells and at most $b := \ell_{\mathrm{max}}^2$ tags, its Hilbert-space dimension is bounded by $d_{\mathrm{blk}} := d_{\mathrm{cell}}^{\ell_{\mathrm{max}} + 2\ell_{\mathrm{max}}^3}$.

Because a general $\widetilde{O}_m$ superposes basis transitions that acquire different phases under $U_\theta^{\mathrm{tag}}$, we expand it within the local operator algebra of block $B_m$ ($m \in \{i\}\cup\mathcal{C}$). In the block's local basis $\ket{u} = \ket{x}_{\mathrm{cell}}\otimes\ket{t}_{\mathrm{tag}}$, the fermion-odd contraction $\widetilde{O}_m$ connects only states of opposite cell fermion parity with matrix elements of modulus at most $1$; expanding it in the odd matrix units of this local algebra gives $\widetilde{O}_m = \sum_{\nu=1}^{d_{\mathrm{blk}}^2} c_{m,\nu} J_{m,\nu}$ with $\abs{c_{m,\nu}} \le 1$ (allowing $c_{m,\nu} = 0$), where each $J_{m,\nu}$ maps a single $\ket{u} \mapsto \ket{u'}$ on $B_m$ and obeys $J_{m,\nu}^2 = 0$ and $\{J_{m,\nu}, J_{m,\nu}^\dagger\} \preceq I$. Because each $J_{m,\nu}$ is odd in the fermion modes of $B_m$ and acts on commuting tags, canonical anticommutation across disjoint blocks gives $\{J_{m,\mu}, J_{m',\nu}\} = \{J_{m,\mu}, J_{m',\nu}^\dagger\} = 0$ ($m \ne m'$). Fixing one index pair $(\mu, \nu)$, write $J_i := J_{i,\mu}$, $J_j := J_{j,\nu}$, and $A_j := J_i^\dagger J_j$ ($j \in \mathcal{C}$). Since $A_j$ connects a single initial and final tag state at both endpoints $i$ and $j$, any diagonal tag-phase unitary $U_{\theta'}^{\mathrm{tag}}$ multiplies $A_j$ by a scalar phase that cancels between $A_j$ and $A_j^\dagger$, giving $U_{\theta'}^{\mathrm{tag}}(A_j\widetilde{\rho} A_j^\dagger)(U_{\theta'}^{\mathrm{tag}})^\dagger = A_j\bigl[U_{\theta'}^{\mathrm{tag}}\widetilde{\rho}(U_{\theta'}^{\mathrm{tag}})^\dagger\bigr]A_j^\dagger$.

Now apply an additional Gaussian phase channel $\mathcal{G}_{g_{\max} I - \Sigma}^{\mathrm{tag}}$ generated by an independent field $\theta' \sim \mathcal{N}(0, g_{\max} I - \Sigma)$ ($g_{\max} I - \Sigma \succeq 0$). 
This channel maps $\widetilde{\rho}$ to $\rho_{\mathrm{ind}} := \mathcal{G}_{g_{\max} I}^{\mathrm{tag}}(\sigma)$ and $A_j\widetilde{\rho} A_j^\dagger$ to $A_j\rho_{\mathrm{ind}} A_j^\dagger$, so root-fidelity monotonicity [Eq.~\eqref{sm:eq:fidelity_mono}] gives
\begin{equation}\label{sm:eq:noise_decouple}
    F_{A_j}(\widetilde{\rho}) = f(\widetilde{\rho}, A_j\widetilde{\rho} A_j^\dagger)
    \le f(\rho_{\mathrm{ind}}, A_j\rho_{\mathrm{ind}} A_j^\dagger)
    = F_{A_j}(\rho_{\mathrm{ind}}) =: f_j.
\end{equation}
In $\rho_{\mathrm{ind}}$, all tag phases $\theta_{\alpha,a} \sim \mathcal{N}(0, g_{\max})$ are independent: for $a \ne a'$ on tag $\alpha$, the phase difference has variance $2g_{\max}$ and produces dephasing $\E[e^{\ii(\theta_{\alpha,a} - \theta_{\alpha,a'})}] = e^{-g_{\max}}$. 
Just as in Eq.~\eqref{eq:purification} of the main text, we purify this independent dephasing by coupling each tag state $\ket{a}_\alpha$ to the normalized bath state
\begin{equation}\label{sm:eq:tag_bath}
    \ket{e_a}_\alpha = \sqrt{1 - e^{-g_{\max}}}\,\ket{a}_{\mathrm{bath},\alpha} + e^{-g_{\max}/2}\ket{\varnothing}_{\mathrm{bath},\alpha},
\end{equation}
where $\{\ket{a}_{\mathrm{bath},\alpha}\} \cup \{\ket{\varnothing}_{\mathrm{bath},\alpha}\}$ are orthonormal ($\braket{e_{a'}}{e_a}_\alpha = e^{-g_{\max}}$ for $a \ne a'$). 
Attaching this bath state to every tag $\alpha$ purifies $\rho_{\mathrm{ind}}$ from $\sigma$; grouping the at most $b$ tag bath states inside each probe block $B_m$ ($m \in \{i\}\cup\mathcal{C}$) forms an independent block bath record whose states have pairwise overlap at least $\delta := e^{-b g_{\max}} > 0$.

\textbf{Step 3 (Shared block-erasure mask).} Purify $\sigma = \Tr_{\mathrm{ref}}\proj{\Phi_0}$ with a reference space $\mathcal{H}_{\mathrm{ref}}$, and attach the bath states~\eqref{sm:eq:tag_bath} to every tag to obtain a purification $\ket{\Psi}$ of $\rho_{\mathrm{ind}}$. Fix a target $j \in \mathcal{C}$ and evaluate $f_j = F_{A_j}(\rho_{\mathrm{ind}}) = \norm{\Tr_{\mathrm{f,tag}}[(A_j\otimes I_{\mathrm{ref,bath}})\proj{\Psi}]}_1$ via Eq.~\eqref{sm:eq:ptrace_lemma}. Because $A_j = J_i^\dagger J_j$ makes a single basis transition on $B_i$ and $B_j$, their bath records factor out as unit-trace-norm dyads and drop out. Let $w$ label the local basis outside $B_i \cup \bigcup_{k\in\mathcal{C}} B_k$ (bath states $\eta_w$) and $u_k$ that of each $B_k$ ($k \in \mathcal{C}\setminus\{j\}$, bath states $\eta_{u_k}$); their fermion-even projectors $\Pi_{w,\mathbf{u}} := \Pi_w\prod_{k\in\mathcal{C}\setminus\{j\}}\Pi_{k,u_k}$ ($\mathbf{u} := (u_k)_{k\in\mathcal{C}\setminus\{j\}}$) act outside $B_i\cup B_j$ and commute with $A_j$. Orthogonality of $\{\Pi_{w,\mathbf{u}}\}$ under $\Tr_{\mathrm{f,tag}}$ leaves $f_j = \norm{Z_j}_1$ with
\begin{equation}\label{sm:eq:Z_block}
    Z_j = \sum_{w,\,\mathbf{u}} \eta_w \otimes \biggl(\bigotimes_{k\in\mathcal{C}\setminus\{j\}} \eta_{u_k}\biggr) \otimes T_j(w, \mathbf{u}), \qquad
    T_j(w, \mathbf{u}) := \Tr_{\mathrm{f,tag}}\bigl[(A_j\Pi_{w,\mathbf{u}}\otimes I_{\mathrm{ref}})\proj{\Phi_0}\bigr],
\end{equation}
generalizing Eq.~\eqref{eq:record_Z}. Applying the triangle inequality over $w$ ($\norm{\eta_w}_1 = 1$, revealing $w$ without erasure) and Lemma~\ref{sm:lem:s8_block_erasure} ($\epsilon = \delta/d_{\mathrm{blk}}^2$) across $k \in \mathcal{C}\setminus\{j\}$ replaces each $\eta_{u_k}$ by $\xi_{u_k} = (1 - r_k)\proj{u_k} + r_k\proj{\varnothing}$ ($0 \le r_k < \epsilon$) at a factor $\prod_{k\in\mathcal{C}\setminus\{j\}}\sqrt{1 - r_k^2/\epsilon^2}$.

Expanding $\bigotimes_{k\in\mathcal{C}\setminus\{j\}}\xi_{u_k}$ over the orthonormal states $\{\ket{u_k}\}\cup\{\ket{\varnothing}\}$ averages over independent erasures on $\mathcal{C}\setminus\{j\}$, which is identical to sampling one shared erased set $E \subseteq \mathcal{C}$ ($\Pr(k\in E) = r_k$ independently) conditioned on $j \in E$. For fixed $E$ ($j \in E$) and revealed outcomes $z = \bigl(w, (u_k)_{k\in\mathcal{C}\setminus E}\bigr)$ outside $B_i\cup\bigcup_{k\in E} B_k$, summing $T_j(w,\mathbf{u})$ over the erased labels $(u_k)_{k\in E\setminus\{j\}}$ uses $\sum_{u_k}\Pi_{k,u_k} = I$ to collapse $\Pi_{w,\mathbf{u}}$ to the shared fermion-even projector $Q_z := \Pi_w\prod_{k\in\mathcal{C}\setminus E}\Pi_{k,u_k}$. Setting $p_z := \Tr(Q_z\sigma)$ and $\sigma_z := Q_z\sigma Q_z/p_z$ (for $p_z > 0$; shared across all $j \in E$), $Q_z = Q_z^2$ and $[Q_z, A_j] = 0$ rewrite the summed reference operator as $\Tr_{\mathrm{f,tag}}[(A_j\otimes I_{\mathrm{ref}})(Q_z\otimes I_{\mathrm{ref}})\proj{\Phi_0}(Q_z\otimes I_{\mathrm{ref}})]$, whose trace norm is $p_z F_{A_j}(\sigma_z)$ by Eq.~\eqref{sm:eq:ptrace_lemma} since $(Q_z\otimes I_{\mathrm{ref}})\ket{\Phi_0}/\sqrt{p_z}$ purifies $\sigma_z$ (and vanishes if $p_z = 0$). Hence, for every $j \in \mathcal{C}$ with $r_j > 0$,
\begin{equation}\label{sm:eq:cond_fidelity}
    f_j\prod_{k\in\mathcal{C}\setminus\{j\}}\sqrt{1 - r_k^2/\epsilon^2}
    \le \E\bigl[F_{A_j}(\sigma_z) \,\big|\, j\in E\bigr].
\end{equation}
Squaring Eq.~\eqref{sm:eq:cond_fidelity} via conditional Cauchy--Schwarz, multiplying by $\Pr(j\in E) = r_j$ (which also holds trivially at $r_j = 0$), and summing over $j \in \mathcal{C}$ yields
\begin{equation}\label{sm:eq:common_block_mask}
    \sum_{j\in\mathcal{C}} r_j f_j^2\prod_{k\in\mathcal{C}\setminus\{j\}}(1 - r_k^2/\epsilon^2)
    \le \E_{E,z}\biggl[\sum_{j\in E} F_{A_j}(\sigma_z)^2\biggr].
\end{equation}

\textbf{Step 4 (Unified fourth-moment bound).} Set $R := \bigl(\sum_{j\in\mathcal{C}} f_j^4\bigr)^{1/2}$. If $R = 0$, then $f_j = 0$ for all $j \in \mathcal{C}$ and this subset contributes nothing to the row. For $R > 0$, choose $r_j = \epsilon f_j^2 / (\sqrt{2}\,R) < \epsilon$. Then $\sum_{j\in\mathcal{C}} r_j^2/\epsilon^2 = 1/2$, so every product in Eq.~\eqref{sm:eq:common_block_mask} is at least $1 - \sum_{j\in\mathcal{C}} r_j^2/\epsilon^2 = 1/2$. Moreover, Cauchy--Schwarz and $\abs{\mathcal{C}} \le M$ give $\sum_{j\in\mathcal{C}} f_j^2 \le \sqrt{M}\,R$, and hence $\E\abs{E} = \sum_{j\in\mathcal{C}} r_j \le \epsilon\sqrt{M/2}$.

Because $J_i$ and $\{J_j\}_{j\in E}$ anticommute across blocks, Lemma~\ref{sm:lem:entropy_row} (proved below) bounds the conditional sum on the right-hand side of Eq.~\eqref{sm:eq:common_block_mask} by $1 + 2\sqrt{2\abs{E}\,S(\sigma_z)}$. For each fixed $E$ and outcome $z$ ($p_z > 0$), the projected joint state $(Q_z\otimes I_{\mathrm{ref}})\ket{\Phi_0}/\sqrt{p_z}$ is pure, so $S(\sigma_z)$ equals the entropy of the conditional reference state on $\mathcal{H}_{\mathrm{ref}}$. Since the measurement acts outside $\mathcal{H}_{\mathrm{ref}}$, averaging over $z$ restores the unmeasured reference marginal of entropy $S(\sigma) = S(\rho_0)$, and concavity of von Neumann entropy gives $\sum_z p_z S(\sigma_z) \le S(\rho_0)$ for every $E$. Applying Cauchy--Schwarz to $\sqrt{\abs{E}}\,\sqrt{S(\sigma_z)}$ over $(E, z)$ gives $\E_{E,z}\bigl[\sqrt{\abs{E}\,S(\sigma_z)}\bigr] \le \bigl(\E\abs{E}\,\E_{E,z}[S(\sigma_z)]\bigr)^{1/2} \le \sqrt{\E\abs{E}\,S(\rho_0)}$, so Eq.~\eqref{sm:eq:common_block_mask} yields
\begin{equation}\label{sm:eq:entropy_mask}
 \frac{\epsilon R}{2\sqrt{2}}
 \le \E_{E,z}\biggl[\sum_{j\in E} F_{A_j}(\sigma_z)^2\biggr]
 \le 1 + 2\sqrt{2\,\E\abs{E}\,S(\rho_0)}
 \le 1 + 2\cdot 2^{1/4}\sqrt{\epsilon}\,M^{1/4}\sqrt{S(\rho_0)}.
\end{equation}
Squaring both sides via $(a + b)^2 \le 2(a^2 + b^2)$ and using $S(\rho_0) \ge 0$ bounds $\sum_{j\in\mathcal{C}} f_j^4 = R^2$ by $\frac{16}{\epsilon^2} + \frac{64\sqrt{2}}{\epsilon}\sqrt{M}\,S(\rho_0) \le C_0\bigl[1 + \sqrt{M}\,S(\rho_0)\bigr]$, where $C_0 := \max\{16/\epsilon^2, 64\sqrt{2}/\epsilon\}$.

To reassemble $F_{ij} = F_{\widetilde{O}_i^\dagger\widetilde{O}_j}(\widetilde{\rho})$, expand $\widetilde{O}_i^\dagger\widetilde{O}_j = \sum_{\mu,\nu=1}^{d_{\mathrm{blk}}^2} c_{i,\mu}^* c_{j,\nu}\,J_{i,\mu}^\dagger J_{j,\nu}$ via Step~2. Since $\abs{c_{i,\mu}^* c_{j,\nu}} \le 1$, the trace-norm triangle inequality and Eq.~\eqref{sm:eq:noise_decouple} give $F_{ij} \le \sum_{\mu,\nu=1}^{d_{\mathrm{blk}}^2} f_{j,\mu\nu}$, where $f_{j,\mu\nu} := F_{J_{i,\mu}^\dagger J_{j,\nu}}(\rho_{\mathrm{ind}})$. Because this sum has $d_{\mathrm{blk}}^4$ nonnegative terms, H\"older's inequality gives $F_{ij}^4 \le (d_{\mathrm{blk}}^4)^3\sum_{\mu,\nu=1}^{d_{\mathrm{blk}}^2} f_{j,\mu\nu}^4$, and summing over $j \in \mathcal{C}$ yields
\[
 \sum_{j\in\mathcal{C}} F_{ij}^4
 \le d_{\mathrm{blk}}^{12}\sum_{\mu,\nu=1}^{d_{\mathrm{blk}}^2}\sum_{j\in\mathcal{C}} f_{j,\mu\nu}^4
 \le d_{\mathrm{blk}}^{16} C_0\bigl[1 + \sqrt{M}\,S(\rho_0)\bigr],
\]
as each inner sum over $j \in \mathcal{C}$ obeys the $R^2$ bound above. Summing over the at most $\widetilde{\ell}_{\max}^2$ subsets $\mathcal{C}$ and adding at most $\widetilde{\ell}_{\max}^2 \le \widetilde{\ell}_{\max}^2\bigl[1 + \sqrt{M}\,S(\rho_0)\bigr]$ from the probes $j$ meeting $\supp(\widetilde{O}_i)$ yields Eq.~\eqref{sm:eq:pure_general} with $C := \widetilde{\ell}_{\max}^2(1 + d_{\mathrm{blk}}^{16} C_0)$ [depending only on $(d_{\mathrm{cell}}, \ell_{\max}, g_{\max})$], since $\Pone_{ij} \le F_{ij}$. Finally, $\Pone$ and $F$ are real symmetric and entrywise nonnegative, so $\lmax(\Pone) \le \lmax(F) \le \max_i\sum_{j=1}^M F_{ij}$, and H\"older's inequality $\sum_{j=1}^M F_{ij} \le M^{3/4}\bigl(\sum_{j=1}^M F_{ij}^4\bigr)^{1/4}$ on each row gives Eq.~\eqref{sm:eq:mixed_general}.
\end{proof}

We now prove the correlation row bound used in Step~4. In a pure state, Pauli exclusion caps the sum of squared correlations along a row at $1$, whereas entanglement between the post-measurement state $\sigma_z$ and the reference system contributes an additional term controlled by $S(\sigma_z)$.

\begin{slemma}[Entropy bound on a correlation row]\label{sm:lem:entropy_row}
Let $J_i$ and $\{J_j\}_{j\in E}$ be operators on a finite-dimensional Hilbert space obeying $J^2 = 0$ and $\{J, J^\dagger\} \preceq I$, with $\{J_\alpha, J_\beta\} = \{J_\alpha, J_\beta^\dagger\} = 0$ for all distinct $\alpha, \beta \in \{i\}\cup E$, and let $n = \abs{E}$. For any density matrix $\sigma$, with $F_A(\sigma) := \norm{\sqrt{\sigma}\,A\sqrt{\sigma}}_1$,
\begin{equation}\label{sm:eq:entropy_row}
    \sum_{j\in E} F_{J_i^\dagger J_j}(\sigma)^2 \le 1 + 2\sqrt{2n S(\sigma)}.
\end{equation}
\end{slemma}

\begin{proof}
Decompose each operator as $J_\alpha = \frac{1}{2}(H_\alpha + \ii H'_\alpha)$, where $H_\alpha = J_\alpha + J_\alpha^\dagger$ and $H'_\alpha = -\ii(J_\alpha - J_\alpha^\dagger)$ are Hermitian contractions since $H_\alpha^2 = (H'_\alpha)^2 = \{J_\alpha, J_\alpha^\dagger\} \preceq I$, and operators with distinct indices in $\{i\}\cup E$ pairwise anticommute because $\{J_\alpha, J_\beta\} = \{J_\alpha, J_\beta^\dagger\} = 0$. Expanding $J_i^\dagger J_j$ into four Hermitian pairs with coefficients of modulus $1/4$, the trace-norm triangle inequality and Cauchy--Schwarz bound $F_{J_i^\dagger J_j}(\sigma)^2$ by the average of the four squared Hermitian fidelities. It therefore suffices to prove $\sum_{j\in E} F_{H_i H_j}(\sigma)^2 \le 1 + 2\sqrt{2n S(\sigma)}$ for pairwise anticommuting Hermitian contractions $H_i$ and $\{H_j\}_{j\in E}$ (assuming $n \ge 1$, as $n = 0$ is trivial).

In two tensor copies of the Hilbert space, set $K_\alpha := H_\alpha\otimes H_\alpha^*$ for $\alpha \in \{i\}\cup E$, where entrywise complex conjugation and transposition are taken in a fixed orthonormal basis.
Because distinct $H_\alpha$ anticommute, the two minus signs cancel across the two copies, so $K_i$ and $\{K_j\}_{j\in E}$ are commuting Hermitian contractions. Setting $K_E := \sum_{j\in E} K_j$ and $Y := K_i K_E$ defines a Hermitian observable, and in the canonical purification $\omega = \kket{\sqrt{\sigma}}\bbra{\sqrt{\sigma}}$, Eq.~\eqref{eq:sandwich} gives
\begin{equation}\label{sm:eq:entropy_collective}
    \sum_{j\in E} F_{H_i H_j}(\sigma)^2
    \le \sum_{j\in E}\Tr(\omega K_i K_j) = \Tr(\omega Y).
\end{equation}
To bound $\Tr(\omega Y)$, compare $\omega$ against a reference state $\tau$, writing $\langle X\rangle_\tau := \Tr(\tau X)$ and $\mu := \langle Y\rangle_\tau$. 
Projectively measuring $Y$ in $\omega$ and $\tau$ yields outcome distributions $P$ and $Q$ obeying $D_{\mathrm{KL}}(P\Vert Q) \le D(\omega\Vert\tau)$ by data processing of the quantum relative entropy $D(\omega\Vert\tau) := \Tr[\omega(\ln\omega - \ln\tau)]$~\cite{watrous2018}.
Applying the variational inequality $\E_P[Z] \le s^{-1}\bigl(D_{\mathrm{KL}}(P\Vert Q) + \ln\E_Q[e^{sZ}]\bigr)$ to $Z = Y - \mu$ gives, for every $s > 0$,
\begin{equation}\label{sm:eq:variational_bridge}
    \Tr(\omega Y) \le \mu + \frac{D(\omega\Vert\tau) + \ln\langle e^{s(Y-\mu I)}\rangle_\tau}{s}.
\end{equation}
Now diagonalize $\sigma = \sum_a p_a\proj{u_a}$ over its nonzero eigenvalues ($p_a > 0$), so that $\kket{\sqrt{\sigma}} = \sum_a \sqrt{p_a}\ket{u_a}\otimes\ket{u_a^*}$, and drop the coherences between distinct Schmidt terms to choose the separable reference state $\tau := \sum_a p_a\proj{u_a}\otimes\proj{u_a^*}$. Since $\omega$ is pure and lies in the span of the orthonormal eigenstates $\{\ket{u_a}\otimes\ket{u_a^*}\}$ of $\tau$, we have $D(\omega\Vert\tau) = -\Tr(\omega\ln\tau) = -\sum_a p_a\ln p_a = S(\sigma)$. Below we use the separability of $\tau$ to show (i)~$\mu \le 1$ and (ii)~$\langle e^{s(Y-\mu I)}\rangle_\tau \le e^{2ns^2}$ for all $s > 0$; substituting both into Eq.~\eqref{sm:eq:variational_bridge} yields $\Tr(\omega Y) \le 1 + S(\sigma)/s + 2ns$, and minimizing over $s > 0$ gives $1 + 2\sqrt{2n S(\sigma)}$ (including at $S(\sigma) = 0$ as $s \to 0^+$).

For~(i), expanding $\tau$ gives $\mu = \sum_a p_a\sum_{j\in E}\abs{\bra{u_a}H_i H_j\ket{u_a}}^2$. The operators $L_j := \ii H_i H_j$ ($j \in E$) are pairwise anticommuting Hermitian contractions, so $\bigl(\sum_{j\in E} v_j L_j\bigr)^2 = \sum_{j\in E} v_j^2 L_j^2 \preceq \bigl(\sum_{j\in E} v_j^2\bigr)I$ for any real coefficients $v_j$. Setting $v_j = \bra{u_a}L_j\ket{u_a}$ bounds each pure-state sum by $1$, and hence $\mu \le 1$.

For~(ii), Jensen's inequality ($e^{-s\mu} \le \langle e^{-sY}\rangle_\tau$), the arithmetic--geometric mean inequality, and the operator bound $\cosh(sY) \preceq \cosh(sK_E)$ (which holds in a joint eigenbasis of the commuting operators $K_i$ and $K_E$ since $\norm{K_i}_{\op} \le 1$) reduce the centered moment generating function to $\cosh(sK_E)$:
\begin{equation}\label{sm:eq:centered_mgf}
    \langle e^{s(Y-\mu I)}\rangle_\tau
    = e^{-s\mu}\langle e^{sY}\rangle_\tau
    \le \langle e^{sY}\rangle_\tau\langle e^{-sY}\rangle_\tau
    \le \langle\cosh(sY)\rangle_\tau^2
    \le \langle\cosh(sK_E)\rangle_\tau^2.
\end{equation}
Because $\tau$ is separable, its partial transpose $T_2$ on the second copy remains a density matrix, $\tau^{T_2} = \sum_a p_a\proj{u_a}\otimes\proj{u_a}$, so $\langle\cosh(sK_E)\rangle_\tau = \Tr\{\tau^{T_2}[\cosh(sK_E)]^{T_2}\} \le \norm{[\cosh(sK_E)]^{T_2}}_{\op}$. Under $T_2$, each $K_j$ maps to $K'_j := H_j\otimes H_j$, and $\{K'_j\}_{j\in E}$ still commute. Fix an ordering $j_1 < \dots < j_n$ of $E$. Since $\{H_\alpha, H_\beta\} = 0$ ($\alpha \ne \beta$) implies $[H_\alpha^2, H_\beta] = 0$, the powers $H_{j_r}^{m_r}$ and $H_{j_t}^{m_t}$ ($r \ne t$) anticommute only when both $m_r$ and $m_t$ are odd; in any ordered monomial $\prod_{r=1}^n K_{j_r}^{m_r}$ of even total degree, an even number $2k$ of exponents $m_r$ are odd, so reversing the second copy under $T_2$ produces the sign $(-1)^{2k(2k-1)/2} = (-1)^k = \ii^{2k}$. In the commuting product below, terms with an odd number of $\ii\sinh(sK'_j)$ factors are anti-Hermitian and drop out under $\operatorname{Re} M := \frac{1}{2}(M + M^\dagger)$, whereas terms with $2k$ such factors carry the same sign $\ii^{2k} = (-1)^k$:
\begin{equation}\label{sm:eq:entropy_moment}
    [\cosh(sK_E)]^{T_2} = \operatorname{Re}\prod_{j\in E}
    [\cosh(sK'_j) + \ii\sinh(sK'_j)], \qquad
    \bigl\lVert[\cosh(sK_E)]^{T_2}\bigr\rVert_{\op}
    \le [\cosh(2s)]^{n/2} \le e^{ns^2},
\end{equation}
where each factor obeys $\norm{\cosh(sK'_j) + \ii\sinh(sK'_j)}_{\op}^2 = \norm{\cosh(2sK'_j)}_{\op} \le \cosh(2s)$. Combining Eqs.~\eqref{sm:eq:centered_mgf} and~\eqref{sm:eq:entropy_moment} gives $\langle e^{s(Y-\mu I)}\rangle_\tau \le e^{2ns^2}$, completing the proof.
\end{proof}

\clearpage
\section{Onsite R\'enyi-2 Spectral Bounds}
\label{sm:renyi2-onsite-majorana}\label{app:pairbounds}

Let \(\rho_g\) be the state obtained from a normalized pure input \(\ket{\psi}\) by independent onsite density dephasing of strength \(0\leq g<\infty\). For one fermion mode per probe, every odd contraction has the form \(O_i=\alpha_i c_i+\beta_i c_i^\dagger\) with \(\max(|\alpha_i|,|\beta_i|)\leq1\). Writing \(\mathcal{Z}_g=\Tr(\rho_g^2)\) and \(A_{ij}=O_i^\dagger O_j\), we denote the R\'enyi-2 correlations by
\[
 (\Ptwo_O)_{ij}
 =\frac{\Tr(\rho_g A_{ij}\rho_g A_{ij}^\dagger)}{\mathcal{Z}_g}
 =\frac{\Tr[(O_i\rho_g O_i^\dagger)(O_j\rho_g O_j^\dagger)]}{\mathcal{Z}_g},
\]
and write \(\Ptwo_c\) for \(O_i=c_i\) and \(\Ptwo_\gamma\) for \(\gamma_i=c_i+c_i^\dagger\). Because \(\rho_g\succeq0\), each entry \((\Ptwo_O)_{ij}=\mathcal{Z}_g^{-1}\norm{\rho_g^{1/2}A_{ij}\rho_g^{1/2}}_2^2\geq0\) is real and nonnegative, and \(\Ptwo_O\succeq0\) since its entries are Hilbert--Schmidt inner products of \(O_i\rho_g O_i^\dagger/\sqrt{\mathcal{Z}_g}\). 
To bound $\lmax(\Ptwo_O)$, we use fermionic anticommutation to express the off-diagonal entries of $\Ptwo_O$ as the negative of a second positive semidefinite Gram matrix $T' \succeq 0$, yielding $\Ptwo_O = D - T'$ for a diagonal matrix $D$; since $T' \succeq 0$, this immediately bounds $\lmax(\Ptwo_O) \le \max_i D_{ii}$ using only single-site two-replica occupation probabilities.

\subsection{Reversing the transition in one replica}
\label{sm:sub:r2_companion}

Set $\kappa := e^{-g}$ and $K_{XY} := \kappa^{\abs{X\symdiff Y}}$.
Vectorizing $\rho_g$ in two commuting copies of the Fock occupation basis $\{\ket{X}\otimes\ket{Y}\}$ gives the normalized two-replica state $\ket{\Psi_g}$ of Eq.~\eqref{eq:doubled} (which reduces at fixed particle number to an attractive onsite Jastrow state, and applies here even when particle number fluctuates). 
Conjugating the bare amplitude $\psi^*(Y) \mapsto \psi(Y)$ of the second replica defines a normalized companion state $\ket{\Psi'_g}$:
\begin{equation}
 \Psi_g(X,Y) = \sqrt{K_{XY}/\mathcal{Z}_g}\,\psi(X)\psi^*(Y), \qquad
 \Psi'_g(X,Y) = \sqrt{K_{XY}/\mathcal{Z}_g}\,\psi(X)\psi(Y),
 \label{sm:eq:odd_doubled}
\end{equation}
which shares the exact same two-replica occupation probabilities $\abs{\Psi'_g(X,Y)}^2 = \abs{\Psi_g(X,Y)}^2$.

For $i \ne j$, write $(\Ptwo_O)_{ij} = \bra{\Psi_g}(A_{ij}\otimes A_{ij}^*)\ket{\Psi_g}$. Because $A_{ij} = O_i^\dagger O_j$ flips the occupations at both $i$ and $j$ while leaving all spectators unchanged, every nonzero transition satisfies $X' = X\symdiff\{i,j\}$ and $Y' = Y\symdiff\{i,j\}$, preserving $\abs{X'\symdiff Y'} = \abs{X\symdiff Y}$ ($K_{X'Y'} = K_{XY}$). Exchanging the initial and final configurations $Y \leftrightarrow Y'$ of the second replica in this sum gives
\[
\begin{split}
 (\Ptwo_O)_{ij}
 &= \frac{1}{\mathcal{Z}_g}\sum_{X,X',Y,Y'} K_{XY}\,\psi^*(X')\psi(X)\psi(Y')\psi^*(Y)\,\bra{X'}A_{ij}\ket{X}\bra{Y'}A_{ij}^*\ket{Y} \\
 &= \frac{1}{\mathcal{Z}_g}\sum_{X,X',Y,Y'} K_{X,Y\symdiff\{i,j\}}\,[\psi(X')\psi(Y')]^*\psi(X)\psi(Y)\,\bra{X'}O_i^\dagger O_j\ket{X}\bra{Y'}A_{ij}^\dagger\ket{Y},
\end{split}
\]
where we used $\bra{Y}A_{ij}^*\ket{Y'} = \bra{Y'}A_{ij}^\dagger\ket{Y}$. By fermionic anticommutation $\{O_i, O_j^\dagger\} = 0$ ($i \ne j$), the second-replica operator becomes $A_{ij}^\dagger = O_j^\dagger O_i = -O_i O_j^\dagger$. Meanwhile, flipping $Y$ at $i$ and $j$ changes the dephasing weight only at the two endpoints: $K_{X,Y\symdiff\{i,j\}} = \kappa^{(-1)^{x_i+y_i} + (-1)^{x_j+y_j}} K_{XY} = \kappa^{S_i + S_j}\sqrt{K_{X'Y'}K_{XY}}$, where $S_i := (-1)^{n_{i\up} + n_{i\dn}}$ equals $+1$ for equal occupations (weight $\kappa$) and $-1$ for unequal occupations (weight $\kappa^{-1}$) at site $i$. Since $O_i\otimes O_i^\dagger$ flips both occupations at site $i$ whenever it acts, it commutes with every $S_m$. Defining
\[
 \ket{v_i} := (O_i\otimes O_i^\dagger)\,\kappa^{S_i}\ket{\Psi'_g},
 \qquad T'_{ij} := \braket{v_i}{v_j},
\]
the exchanged sum reduces to $(\Ptwo_O)_{ij} = -T'_{ij}$ for all $i \ne j$. Restoring the $i = j$ diagonal yields the companion identity
\begin{equation}
 \Ptwo_O = \diag_i\!\left((\Ptwo_O)_{ii} + T'_{ii}\right) - T',
 \qquad T' \succeq 0.
 \label{eq:sm-onsite-odd-companion}
\end{equation}
Because $T'$ is a Gram matrix ($v^\dagger T' v = \norm{\sum_i v_i\ket{v_i}}^2 \ge 0$), bounding $\lmax(\Ptwo_O)$ reduces directly to bounding the single-site diagonal entries $(\Ptwo_O)_{ii} + T'_{ii}$.

\subsection{Single-fermion and Majorana probes}

At site $i$, denote the two-replica occupation probabilities in $\ket{\Psi'_g}$ (equivalently $\ket{\Psi_g}$) by $b_i := \Pr(00)$, $d_i := \Pr(11)$, and $q_i := \Pr(10) = \Pr(01)$, with $b_i + 2q_i + d_i = 1$. Splitting $p_X := \abs{\psi(X)}^2$ according to $x_i \in \{0,1\}$ into two vectors $p^{(0)}, p^{(1)}$ on the $V - 1$ spectators, where the spectator kernel $K_{\mathrm{sp}} = \bigl(\begin{smallmatrix}1&\kappa\\\kappa&1\end{smallmatrix}\bigr)^{\otimes(V-1)} \succeq 0$ is positive semidefinite, we have $\mathcal{Z}_g b_i = (p^{(0)})^T K_{\mathrm{sp}} p^{(0)}$, $\mathcal{Z}_g d_i = (p^{(1)})^T K_{\mathrm{sp}} p^{(1)}$, and $\mathcal{Z}_g q_i = \kappa\,(p^{(1)})^T K_{\mathrm{sp}} p^{(0)}$. Cauchy--Schwarz for $K_{\mathrm{sp}}$ therefore gives $q_i \le \kappa\sqrt{b_i d_i} \le \frac{\kappa}{2}(b_i + d_i)$, which implies $(\kappa^{-1} - 1)\,2q_i \le (1 - \kappa)(b_i + d_i)$ and hence
\begin{equation}
 h_i := \avg{\kappa^{S_i}}_{\Psi'_g}
 = \kappa(b_i + d_i) + 2\kappa^{-1}q_i \le b_i + d_i + 2q_i = 1.
 \label{sm:eq:r2_flip}
\end{equation}
For any onsite odd contraction ($\norm{O_i}_{\op} \le 1$), we have $(\Ptwo_O)_{ii} \le 1$ and $T'_{ii} \le \avg{\kappa^{2S_i}}_{\Psi'_g}$, with equality in both for Majorana probes $\gamma_i = c_i + c_i^\dagger$. Using $1 + \kappa^{2S_i} = (\kappa + \kappa^{-1})\kappa^{S_i} = 2\cosh g\,\kappa^{S_i}$ in Eq.~\eqref{eq:sm-onsite-odd-companion} gives
\begin{equation}
 \Ptwo_O \preceq 2\cosh g\,\diag_i(h_i) - T', \qquad
 \lmax(\Ptwo_O) \le 2\cosh g,
 \label{eq:sm-renyi2-majorana-bound}
\end{equation}
with equality on the left for $\Ptwo_\gamma$, establishing Eq.~\eqref{eq:P2_bound} of the Letter with $\widetilde{C}_g = 2\cosh g$.

For single-fermion hopping $O_i = c_i$, we have $(\Ptwo_c)_{ii} = d_i$, while $c_i\otimes c_i^\dagger$ acts only on occupation $10$ ($S_i = -1$), so $T'_{ii} = \kappa^{-2}q_i$. Letting $T'_0 \succeq 0$ be the Gram matrix of $(c_i\otimes c_i^\dagger)\ket{\Psi'_g}$, Eq.~\eqref{eq:sm-onsite-odd-companion} becomes
\begin{equation}
 \Ptwo_c = \diag_i(d_i + \kappa^{-2}q_i) - \kappa^{-2}T'_0.
 \label{sm:eq:r2_exact_matrix}
\end{equation}
Substituting $b_i + d_i = 1 - 2q_i$ into Eq.~\eqref{sm:eq:r2_flip} gives $2(\kappa^{-2} - 1)q_i = \kappa^{-1}h_i - 1 \le e^g - 1$; combined with $d_i + q_i \le 1$, this already yields the tighter bound $d_i + \kappa^{-2}q_i \le (1 + e^g)/2$. Keeping $b_i$ sharpens this bound further: for $\kappa \ge 1/\sqrt{2}$ ($\kappa^{-2} \le 2$), normalization directly gives $d_i + \kappa^{-2}q_i \le d_i + 2q_i \le 1$; for $\kappa < 1/\sqrt{2}$, setting $\widetilde{C}_{g,c} := (2\kappa\sqrt{1 - \kappa^2})^{-1} > 1$ gives $\kappa(\kappa^{-2} - 2\widetilde{C}_{g,c}) = 2\sqrt{\widetilde{C}_{g,c}(\widetilde{C}_{g,c} - 1)}$, so $q_i \le \kappa\sqrt{b_i d_i}$ completes the square
\[
 \widetilde{C}_{g,c} - (d_i + \kappa^{-2}q_i)
 = (\widetilde{C}_{g,c} - 1)d_i + \widetilde{C}_{g,c} b_i - (\kappa^{-2} - 2\widetilde{C}_{g,c})q_i
 \ge \bigl(\sqrt{(\widetilde{C}_{g,c} - 1)d_i} - \sqrt{\widetilde{C}_{g,c} b_i}\bigr)^2 \ge 0.
\]
Consequently, $\lmax(\Ptwo_O)/V \to 0$ as $V \to \infty$ at any fixed finite $g$, with uniform upper bounds over all volumes and pure states given by
\begin{equation}
 \widetilde{C}_{g,c} =
 \begin{cases}
  1, & e^{-g} \ge 1/\sqrt{2},\\[2pt]
  (2e^{-g}\sqrt{1 - e^{-2g}})^{-1}, & e^{-g} < 1/\sqrt{2},
 \end{cases}
 \qquad \widetilde{C}_{g,\gamma} = 2\cosh g.
 \label{sm:eq:r2_opt}
\end{equation}

\subsection{Finite-size crossover at \texorpdfstring{$g = \ln V + O(1)$}{g = ln V + O(1)}}\label{sm:sub:r2_crossover}

Consider any normalized definite-parity state $\ket{\psi} = \sum_{X\subseteq\Lambda}\psi(X)\ket{X}$ (including fixed-$N$ states), with $t = e^{-g/2}$ and $\kappa = t^2 = e^{-g}$. Setting $D := \diag_X(\psi(X))$ and $K_t := \bigl(\begin{smallmatrix}1&t\\t&1\end{smallmatrix}\bigr)^{\otimes V} \succeq 0$ on $\{0,1\}^V$, Eq.~\eqref{eq:channel} writes $\rho_g = D K_t D^\dagger$ and $\rho_\infty = D D^\dagger$. Because all $X, Y$ in the support of $D$ share the same parity, $\abs{X\symdiff Y}$ is always even, so $D K_t D^\dagger = D K_{-t} D^\dagger$. Since $K_t$ and $K_{-t}$ commute with $K_t K_{-t} = (1 - t^2)^V I$, expanding $(K_t^{1/2} - K_{-t}^{1/2})^2 \succeq 0$ gives $\frac{1}{2}(K_t + K_{-t}) \succeq (1 - \kappa)^{V/2} I$ and hence $\rho_g = \frac{1}{2}D(K_t + K_{-t})D^\dagger \succeq (1 - \kappa)^{V/2}\rho_\infty$. Meanwhile, with $p_X = \abs{\psi(X)}^2$ ($\norm{p}_2^2 = \mathcal{Z}_\infty$) and $\norm{K_\kappa}_{\op} = (1 + \kappa)^V$, the purity obeys $\mathcal{Z}_g = p^T K_\kappa p \le (1 + \kappa)^V\norm{p}_2^2 \le e^{V\kappa}\mathcal{Z}_\infty$.

For any probes with $A_{ij} = O_i^\dagger O_j$, operator monotonicity $\sqrt{\rho_g} \succeq (1-\kappa)^{V/4}\sqrt{\rho_\infty}$~\cite{bhatia1997} and positivity of $\Tr(B A_{ij} C A_{ij}^\dagger)$ for $B, C \succeq 0$ then give the entrywise bounds
\begin{equation}\label{sm:eq:crossover_bounds}
 \Pone_{ij}(g) \ge (1-\kappa)^{V/2} \Pone_{ij}(\infty), \qquad
 \Ptwo_{ij}(g) \ge (1-\kappa)^V e^{-V\kappa}\,\Ptwo_{ij}(\infty).
\end{equation}
Since both correlator matrices are real symmetric and entrywise nonnegative, evaluating Rayleigh quotients on nonnegative leading eigenvectors of $\Pone(\infty)$ and $\Ptwo(\infty)$ gives the same bounds for $\lmax(\Pone(g))$ and $\lmax(\Ptwo(g))$. Whenever $Ve^{-g} = O(1)$ as $V \to \infty$ ($g \ge \ln V - O(1)$), both $(1-\kappa)^{V/2}$ and $e^{-V\kappa}$ stay bounded away from zero, so any state with $\lmax = \Theta(V)$ at full dephasing retains $\lmax = \Theta(V)$. In particular, $\ket{\psi_{\mathrm{eq}}}$ at filling $\nu \in (0,1)$ (for $O_i = c_i$) and $2^{-(V-1)/2}\sum_{\abs{X}\text{ even}}\ket{X}$ (for $O_i = \gamma_i$) saturate the $e^g$ scaling of $C_g$ and $\widetilde{C}_g$.

\section{Integrated R\'enyi-2 Tails under Onsite Dephasing}
\label{app:tailproofs}\label{app:finiterangedephasing}

While Section~\ref{app:pairbounds} bounds the largest eigenvalue of $\Ptwo$, here we analyze its spatial tail beyond distance $R$ using the discrete Hubbard--Stratonovich representation in Eq.~\eqref{eq:pos_filter}. An Ising auxiliary field expresses $\Ptwo$ as a positive average over locally filtered pure states; for any pure fermionic Gaussian state, this filtering preserves Gaussianity and locally reweights the occupied orbitals or Nambu spinors. We show that reorthogonalizing these modes preserves the clean integrated tail exponent, establishing Eq.~\eqref{eq:slater_tail}.

\subsection{Hirsch decomposition and Gaussian reweighting}
\label{sm:sub:r2_pos_filter}
In the two-replica representation of Eq.~\eqref{eq:doubled}, $\Ptwo_{ij} = \bra{\Psi_g}(A_{ij}\otimes A_{ij}^*)\ket{\Psi_g}$ sandwiches $A_{ij}\otimes A_{ij}^*$ between two factors of $e^{-\frac{g}{2}\sum_k (n_{k\up}-n_{k\dn})^2}$. For any onsite fermion-odd operators $\{O_i\}$ with $A_{ij} = O_i^\dagger O_j$, the operator $A_{ij}\otimes A_{ij}^*$ commutes with $(n_{k\up}-n_{k\dn})^2$ at every site $k$ (for $i=j$, $A_{ii}$ is diagonal in the occupation basis; for $i\ne j$, $A_{ij}\otimes A_{ij}^*$ flips both occupations at $i$ and $j$). Combining the two dephasing factors into $e^{-g\sum_k (n_{k\up}-n_{k\dn})^2}$, we apply the discrete Hubbard--Stratonovich transformation~\cite{hirsch1983} with $\cosh\lambda = e^g$ ($\lambda \ge 0$),
\begin{equation}\label{sm:eq:hirsch_op}
e^{-g(n_{k\up} - n_{k\dn})^2} = \frac{e^{-g}}{2}\sum_{s_k = \pm 1} e^{\lambda s_k (n_{k\up} + n_{k\dn} - 1)},
\end{equation}
which decouples the combined channel as $(e^{-g}/2)^V \sum_{s\in\{\pm 1\}^\Lambda} \widetilde{D}_s^2 \otimes \widetilde{D}_s^2$, where $\widetilde{D}_s = e^{\frac{\lambda}{2}\sum_k s_k(n_k - 1/2)}$ differs from $D_s = e^{\frac{\lambda}{2}\sum_k s_k n_k}$ in Eq.~\eqref{eq:pos_filter} only by a scalar factor. Inserting the observable back into the middle via $A_{ij}\widetilde{D}_s^2 = \widetilde{D}_s(D_s^{-1}A_{ij}D_s)\widetilde{D}_s$ (and setting $A_{ij}=I$ in the denominator) turns $\Ptwo_{ij}$ directly into
\begin{equation}\label{sm:eq:dqmc_ratio}
\Ptwo_{ij} = \frac{\sum_{s\in\{\pm 1\}^\Lambda} \bigl|\bra{\psi}\widetilde{D}_s (D_s^{-1} A_{ij} D_s)\widetilde{D}_s\ket{\psi}\bigr|^2}{\sum_{s\in\{\pm 1\}^\Lambda} \norm{\widetilde{D}_s\ket{\psi}}^4}
= \E_s\Bigl[\abs{\bra{\psi_s} D_s^{-1} A_{ij} D_s \ket{\psi_s}}^2\Bigr],
\end{equation}
where $\ket{\psi_s} = D_s\ket{\psi}/\norm{D_s\ket{\psi}}$ and $\E_s[\cdot]$ averages over $s \in \{\pm 1\}^\Lambda$ with positive weight proportional to $\norm{\widetilde{D}_s\ket{\psi}}^4$, establishing Eq.~\eqref{eq:pos_filter}.

Specializing to single-fermion hopping $O_i = c_i$, the diagonal satisfies $D_s^{-1} n_i D_s = n_i$, while for $i \ne j$ we have $D_s^{-1} c_i^\dagger c_j D_s = e^{-\frac{\lambda}{2}(s_i - s_j)} c_i^\dagger c_j$. Moreover, because $n_k - \tfrac{1}{2}$ anticommutes with $c_k$ and $c_k^\dagger$, each endpoint obeys $e^{\frac{\lambda}{2}s_k(n_k - 1/2)} c_k^\pm e^{\frac{\lambda}{2}s_k(n_k - 1/2)} = c_k^\pm$, so $\bra{\psi}\widetilde{D}_s c_i^\dagger c_j \widetilde{D}_s\ket{\psi}$ is independent of $(s_i, s_j)$. Summing $e^{-\lambda(s_i - s_j)}$ over $(s_i, s_j) \in \{\pm 1\}^2$ in the numerator of Eq.~\eqref{sm:eq:dqmc_ratio} simply contributes $\frac{1}{4}\sum_{s_i,s_j=\pm 1} e^{-\lambda(s_i - s_j)} = \cosh^2\lambda = e^{2g}$, yielding
\begin{equation}\label{sm:eq:r8_pos_filter_general}
\Ptwo_{ij} = e^{2g}\,\E_s\Bigl[\abs{\avg{c_i^\dagger c_j}_{\psi_s}}^2\Bigr] \quad (i \ne j),
\qquad \Ptwo_{ii} = \E_s\bigl[\avg{n_i}_{\psi_s}^2\bigr].
\end{equation}

Now consider a Slater determinant $\ket{\psi} = \prod_{\alpha=1}^N \bigl(\sum_{i\in\Lambda} B_{i\alpha} c_i^\dagger\bigr)\ket{0}$ on a periodic $d$-dimensional lattice of linear size $L$ with a fixed number of modes per unit cell ($V$ modes in total), where $B$ is a $V\times N$ matrix of orthonormal occupied orbitals ($B^\dagger B = I_N$) and $(\Pi_L)_{ij} = \avg{c_j^\dagger c_i}_\psi = (B B^\dagger)_{ij}$ is the clean one-body projector. Since $D_s c_i^\dagger D_s^{-1} = e^{\frac{\lambda}{2}s_i} c_i^\dagger$, the filter $D_s$ maps $B \mapsto W_s B$ with $W_s = \diag_i\bigl(e^{\frac{\lambda}{2}s_i}\bigr)$. For any positive diagonal matrix $W$, reorthogonalizing $WB$ gives the dressed projector
\begin{equation}
 Q_W(\Pi_L) = W B (B^\dagger W^2 B)^{-1} B^\dagger W, \qquad
 Q_{W^{-1}}\bigl(Q_W(\Pi_L)\bigr) = \Pi_L,
 \label{eq:QW}
\end{equation}
so $\ket{\psi_s}$ has one-body projector $Q_{W_s}(\Pi_L)$, with $\abs{\avg{c_i^\dagger c_j}_{\psi_s}}^2 = \abs{Q_{W_s}(\Pi_L)_{ji}}^2$. 
Let $\dist_L(i,j)$ denote the periodic $\ell^\infty$ (maximum-coordinate) distance between the unit cells of modes $i$ and $j$, and define the normalized Hilbert--Schmidt norm and exterior tail weight of any $V\times V$ matrix $A$ by
\[
 \norm{A}_{2,L} = V^{-1/2}\norm{A}_2, \qquad
 \tau_{L,R}(A)^2 = \frac{1}{V}\sum_{\dist_L(i,j) > R} \abs{A_{ij}}^2.
\]
For any $R \ge 0$, $\dist_L(i,j) > R$ implies $i \ne j$, so Eq.~\eqref{sm:eq:r8_pos_filter_general} yields the exact finite-volume identity
\begin{equation}
 T_{g,L}(R) := \frac{1}{V}\sum_{\dist_L(i,j) > R} \Ptwo_{ij}
   = e^{2g}\,\E_s\Bigl[\tau_{L,R}\bigl(Q_{W_s}(\Pi_L)\bigr)^2\Bigr].
 \label{sm:eq:r2_tail_average}
\end{equation}

\subsection{Stability of the integrated Slater tail}
\label{app:tailnotation}
\begin{stheorem}[Integrated tail under onsite dephasing]\label{thm:slatertail}
Suppose the clean Slater tail $\mathcal{T}_{0,L}(R)=\tau_{L,R}(\Pi_L)^2$ converges at each fixed integer $R \ge 0$ as $L\to\infty$, with $cR^{-\beta}\leq \lim_{L\to\infty}\mathcal{T}_{0,L}(R)\leq CR^{-\beta}$ for all sufficiently large $R$ and some $\beta>0$. At every fixed $0\leq g<\infty$, there are $0<c_g\leq c'_g<\infty$ such that
\begin{equation}
 c_gR^{-\beta}\ \leq\ \liminf_{L\to\infty}T_{g,L}(R)
 \ \leq\ \limsup_{L\to\infty}T_{g,L}(R)\ \leq\ c'_g R^{-\beta}
 \label{eq:algebraictailpreservation}
\end{equation}
for all sufficiently large $R$. No translation invariance of the occupied orbitals is required.
\end{stheorem}

\begin{proof}
Each Ising configuration in Eq.~\eqref{sm:eq:r2_tail_average} satisfies $\cond(W_s)\leq e^\lambda$, independently of $L$. We show that the clean upper and lower power laws hold uniformly for $\tau_{L,R}(Q_W(\Pi_L))^2$ over all positive diagonal $W$ with $\cond(W)\leq e^\lambda$. Equation~\eqref{sm:eq:r2_tail_average} then gives the result by averaging.

\emph{Projector flow and spatial truncation.}
Set $D=\ln W$, subtracting a scalar so that $\|D\|_{\op}\leq \tfrac{1}{2}\ln\cond(W) \leq \lambda/2$. Follow the occupied orbitals from $B$ to $e^{tD}B$ for $0\leq t\leq1$, and denote their orthogonal projector by $Q(t)$. Differentiating Eq.~\eqref{eq:QW} gives
\begin{equation}
 \dot Q=DQ+QD-2QDQ,\qquad Q(0)=\Pi_L,\qquad Q(1)=Q_W(\Pi_L).
 \label{sm:eq:r2_proj_flow}
\end{equation}
The first two terms rescale a matrix element at its endpoints, while the last term comes from orbital reorthogonalization and contains just two factors of $Q$. Thus a change in the tail at a large distance requires weight at a comparable distance in $Q$ itself. More precisely, at every integer $\ell\geq1$,
\begin{equation}
 \tau_{L,8\ell}(\dot Q)\ \leq\ C_*\,\tau_{L,\ell}(Q),
 \qquad C_* := (2 + 3^d)\lambda.
 \label{sm:eq:r2_range_flow}
\end{equation}
To see this, for $L\leq16\ell$ we have $\dist_L(i,j)\leq\lfloor L/2\rfloor\leq8\ell$, so the exterior at $8\ell$ is empty and $\tau_{L,8\ell}(\dot Q)=0$. For $L>16\ell$, partition each periodic coordinate into intervals of lengths in $[\ell,2\ell]$ and form their product boxes. Retain in $\widetilde Q$ the blocks of $Q$ between boxes that coincide or touch along each coordinate. This includes all entries at distance at most $\ell$, and the retained entries have range at most $4\ell$, so $\|Q-\widetilde Q\|_{2,L}\leq\tau_{L,\ell}(Q)$. Each box couples to at most $3^d$ boxes and each block has operator norm at most $\|Q\|_{\op}\leq1$, giving $\|\widetilde Q\|_{\op}\leq3^d$ by the block row and column sums. Substituting $\widetilde Q$ for $Q$ on the right of Eq.~\eqref{sm:eq:r2_proj_flow} produces a matrix $\dot Q_{\mathrm{loc}} = D\widetilde Q + \widetilde Q D - 2\widetilde Q D\widetilde Q$ of range at most $8\ell$. Applying $\|ABC\|_{2,L}\leq\|A\|_{\op}\|B\|_{2,L}\|C\|_{\op}$ to the difference
\[
 \dot Q - \dot Q_{\mathrm{loc}} = D(Q-\widetilde Q) + (Q-\widetilde Q)D - 2(Q-\widetilde Q)DQ - 2\widetilde Q D(Q-\widetilde Q)
\]
bounds $\tau_{L,8\ell}(\dot Q) = \tau_{L,8\ell}(\dot Q - \dot Q_{\mathrm{loc}}) \leq \|\dot Q - \dot Q_{\mathrm{loc}}\|_{2,L}$ by $(1 + 1 + 2\|Q\|_{\op} + 2\|\widetilde Q\|_{\op})\|D\|_{\op}\|Q-\widetilde Q\|_{2,L} \leq 2(2 + 3^d)\|D\|_{\op}\,\tau_{L,\ell}(Q) \leq C_*\,\tau_{L,\ell}(Q)$.

\emph{Forward and reverse flow across scales.}
Write \(\tau_j(t)=\tau_{L,8^j}(Q(t))\) for \(j\geq1\), and set \(\tau_j(t)=1\) for \(j\leq0\). Here \(\|Q(t)\|_{2,L}^2=\rank(\Pi_L)/V\leq1\). By Eq.~\eqref{sm:eq:r2_range_flow}, the change in \(\tau_j\) along any time interval is bounded by \(C_*\) times the integral of \(\tau_{j-1}\) on that interval. Iterating this inequality gives, in either direction,
\begin{equation}
 \tau_j(t)\leq\sum_{n\geq0}\frac{(C_*|t-t'|)^n}{n!}\,\tau_{j-n}(t').
 \label{sm:eq:r2_flow_scales}
\end{equation}
The factorial is the volume of the ordered time integrals. It controls arbitrarily many successive transfers between distance scales.

Put \(u=\beta/2\). The clean upper bound gives \(\limsup_L \tau_j(0)\leq A\,8^{-uj}\), enlarging \(A\) to cover small \(j\). Applying Eq.~\eqref{sm:eq:r2_flow_scales} from \(0\) to \(1\) gives \(\limsup_L\sup_W \tau_j(1)\leq A'8^{-uj}\), where \(A'=A\exp(C_*8^u)\). The bound \(\tau_j\leq1\) justifies taking the thermodynamic limit term by term against the factorial weights.

For the lower bound, start from the clean tail at the larger distance \(8^{j+m}\) and use Eq.~\eqref{sm:eq:r2_flow_scales} from \(1\) to \(0\). The terms \(n\leq m\) are bounded by \(e^{C_*}\tau_j(1)\), by monotonicity in radius. The terms \(n>m\) satisfy the upper bound just proved. Hence for sufficiently large \(j\),
\[
 \sqrt c\,8^{-u(j+m)}
 \ \leq\ e^{C_*}\liminf_{L\to\infty}\inf_W \tau_j(1)
       + A'8^{-u(j+m)}\sum_{n>m}\frac{(C_*8^u)^n}{n!}.
\]
Choose \(m\) once so that the coefficient from the last sum is at most \(\sqrt c/2\). This leaves a positive lower bound proportional to \(8^{-uj}\), uniform in \(W\). Monotonicity fills the gaps between successive radii \(8^j\). Squaring and using Eq.~\eqref{sm:eq:r2_tail_average} proves the theorem.
\end{proof}

The same estimates apply to the tail of any pointwise thermodynamic limit of the cell-averaged correlator. Indeed, one can first sum over the finite annulus \(R<\dist\leq S\) and then send \(S\to\infty\), since the upper bound controls the omitted weight by \(c'_g S^{-\beta}\). Because \(\dist_L(i,j)\leq\abs{\vect{r}_i-\vect{r}_j}_L\leq\sqrt{d}\,\dist_L(i,j)\) and exterior tails decrease monotonically with \(R\), the same two-sided \(R^{-\beta}\) bounds (with rescaled positive constants \(c_g,c'_g\)) hold for the Euclidean exterior tail \(T_g(R)\) in Eq.~\eqref{eq:slater_tail} of the Letter. For any fixed \(b>1\) large enough that \(c'_g b^{-\beta}<c_g/2\), subtracting the two tails and dividing by the shell volume gives a mean of order \(R^{-(d+\beta)}\) on \(R<\dist\leq bR\). If the clean tail decays faster than any power, the forward estimate alone preserves that property.

\subsection{Definite parity and Majorana probes}
\label{sm:sub:r2_majorana_tail}
For a pure fermionic Gaussian state with definite parity, particle number may fluctuate. A Gaussian filter now acts on both the normal and anomalous one-body correlations. Group the Nambu operators by site as \(\chi_i=(c_i,c_i^\dagger)^T\) and write
\[
 (\Gamma_{\rm BdG})_{i\alpha,j\nu}=\langle \chi_{i\alpha}^\dagger \chi_{j\nu}\rangle_\psi .
\]
In the quasiparticle vacuum basis of a pure Gaussian state, this matrix consists of zero and identity blocks and is therefore a rank-\(V\) projector. A vector \(v\) is in its kernel precisely when \(\sum_{i\alpha}v_{i\alpha}\chi_{i\alpha}\) annihilates the state. Conjugating this annihilator by \(D_s\) multiplies its coefficients at site \(i\) by \(\diag(e^{-\lambda s_i/2},e^{\lambda s_i/2})\). The filtered state \(\ket{\psi_s}\) is again a quasiparticle vacuum, and taking the orthogonal complement of the transformed kernel gives its occupied Nambu projector
\[
 Q_{\mathcal W_s}(\Gamma_{\rm BdG}),\qquad
 \mathcal W_s=\bigoplus_i\diag\bigl(e^{\lambda s_i/2},e^{-\lambda s_i/2}\bigr),
\]
where \(\mathcal W_s\) satisfies \(\cond(\mathcal W_s)\leq e^\lambda\) in every realization. The proof of Eq.~\eqref{sm:eq:r2_flow_scales} applies to this doubled one-body space with the same distance and normalization.

It remains to connect this projector to a measured Majorana component. Let \(P^{ab}_{g,ij}\) denote the R\'enyi-2 correlator for \(A_{ij}=\gamma_i^a\gamma_j^b\), where \(\gamma_i^1=c_i+c_i^\dagger\) and \(\gamma_i^2=\ii(c_i^\dagger-c_i)\). For \(i\ne j\) let \(z\) collect the four entries \(\langle \chi_{i\alpha}^\dagger \chi_{j\nu}\rangle_{\psi_s}\). Expanding \(\gamma_i^a\gamma_j^b\) in the four corresponding monomials multiplies these entries by phases, which form a diagonal matrix \(\Phi_{ab}\). When two monomials are paired in the R\'enyi-2 numerator, their endpoint occupations either agree (weight \(1\)) or differ (weight \(\kappa = e^{-g}\)). The field average already contributes \(\kappa\) at each endpoint, just as in Eq.~\eqref{sm:eq:r8_pos_filter_general}. Restoring the physical endpoint weights gives
\begin{equation}
 P^{ab}_{g,ij}=\kappa^{-2}\E_s\!\left[(\Phi_{ab}z)^\dagger(H_\kappa\otimes H_\kappa)(\Phi_{ab}z)\right],
 \qquad H_\kappa=\begin{pmatrix}1&\kappa\\\kappa&1\end{pmatrix}.
 \label{sm:eq:r2_maj_axes}
\end{equation}
At either endpoint the coefficient vectors of \(\gamma^1,\gamma^2\) are orthogonal and each has squared length two. Averaging over the four choices of \(a,b\) thus removes every cross term. The eigenvalues \(1\pm \kappa\) of \(H_\kappa\) then give
\begin{equation}
 \overline P_{g,ij}:=\frac14\sum_{a,b=1}^2 P^{ab}_{g,ij}
 =e^{2g}\E_s\!\left[\norm{Q_{\mathcal W_s}(\Gamma_{\rm BdG})_{ij}}_2^2\right],
 \qquad
 (1-\kappa)^2\overline P_{g,ij}\leq P^{ab}_{g,ij}\leq(1+\kappa)^2\overline P_{g,ij}.
 \label{sm:eq:r2_maj_compare}
\end{equation}
Here \(ij\) denotes the full \(2\times2\) Nambu site block, whose clean weight \(\norm{(\Gamma_{\rm BdG})_{ij}}_2^2=2(|\langle c_i^\dagger c_j\rangle_\psi|^2+|\langle c_i c_j\rangle_\psi|^2)\) (\(i\ne j\)) equals twice the one-body correlator in \(\mathcal{T}_0(R)\) of the Letter. If its clean integrated weight \(\tau_{L,R}(\Gamma_{\rm BdG})^2\) has a thermodynamic limit of order \(R^{-\beta}\), applying the projector proof to Eq.~\eqref{sm:eq:r2_maj_compare} gives the same exponent for the averaged Majorana tail at all finite \(g\), and for each fixed Majorana component at \(0<g<\infty\). This includes the probe \(\gamma_i=c_i+c_i^\dagger\) in Eq.~\eqref{eq:slater_tail} of the Letter.

At \(g=0\) the lower comparison factor vanishes, and a given Majorana axis can miss an entire algebraic tail. For example, the half-filled one-dimensional Fermi sea has real hopping \(G_{ij}=\sin[\pi(i-j)/2]/[\pi(i-j)]\) for \(i\ne j\). Hence \(\langle\gamma_i^1\gamma_j^1\rangle=G_{ij}-G_{ji}=0\), even though the clean integrated Nambu weight decays as \(R^{-1}\). Equation~\eqref{sm:eq:r2_maj_compare} gives an \(R^{-1}\) integrated tail for this same Majorana probe at every fixed \(g>0\).

\end{document}